\documentclass[letterpaper,11pt]{article}
\usepackage[style=alphabetic,maxbibnames=99,maxalphanames = 5]{biblatex}
\usepackage{textcomp}
\usepackage{fullpage}

\usepackage{hyperref,enumitem}

\usepackage{amsmath,amsthm,amsfonts,amssymb,mathtools,subcaption,cleveref,array}
\usepackage[dvipsnames]{xcolor}
\usepackage{graphicx}
\usepackage{bbm}
\usepackage{algorithm}
\usepackage{tikz}
\usetikzlibrary{shapes.geometric}
\usepackage[noend]{algpseudocode}
\usepackage{float}
\usepackage{parskip}
\usepackage{xspace}

\definecolor{mygreen}{RGB}{34,164,31}
\hypersetup{
    colorlinks=true,
    linkcolor=blue,
    anchorcolor = red,
    citecolor = mygreen,
    filecolor=magenta,
    urlcolor=cyan}

\def \E {\mathbb{E}}

\def \cA {\mathcal{A}}
\def \cC {\mathcal{C}}

\def \cP {\mathcal{P}}
\def \cD {\mathcal{D}}
\def \cS {\mathcal{S}}
\def \cO {\mathcal{O}}

\def \N {\mathbb{N}}
\def \eps {\varepsilon}

\def \ind {\scalebox{1.2}{$\mathbbm{1}$}}

\theoremstyle{plain}
\newtheorem{theorem}{Theorem}[section]

\newtheorem{lemma}[theorem]{Lemma}
\newtheorem{claim}[theorem]{Claim}
\newtheorem{corollary}[theorem]{Corollary}
\newtheorem{observation}[theorem]{Observation}
\theoremstyle{definition}
\newtheorem{definition}[theorem]{Definition}

\newcommand{\floor}[1]{\left\lfloor #1 \right\rfloor}
\newcommand{\ceil}[1]{\left\lceil #1 \right\rceil}

\makeatletter
\newcommand\newsubcommand[3]{\newcommand#1{#2\sc@sub{#3}}}
\def\sc@sub#1{\def\sc@thesub{#1}\@ifnextchar_{\sc@mergesubs}{_{\sc@thesub}}}
\def\sc@mergesubs_#1{_{\sc@thesub#1}}
\makeatother

\newcommand{\del}{\delta}

\newsubcommand{\yijk}{Y}{j,k}
\newsubcommand{\yijkI}{Y}{j_1,k_1}
\newsubcommand{\yijkII}{Y}{j_2,k_2}
\newsubcommand{\vi}{v}{i}

\newsubcommand{\wij}{w}{i,j}
\newsubcommand{\wik}{w}{i,k}

\newcommand{\ex}{\mathrm{ex}}

\newcommand{\erdosstone}{\text{Erd{\H o}s-Stone}\xspace}
\newcommand{\dplusview}{\cD^+\text{-}view}
\newcommand{\dminusview}{\cD^-\text{-}view}

\newcommand{\degr}[1]{d_{#1}}
\newcommand{\neigh}[1]{N^{(#1)}}
\newcommand{\makergraph}[1]{G^{(#1)}}

\newcommand{\FreenessTest}{\textsf{Procedure}}
\newcommand{\FreenessEmbed}{\textsf{Embed}_\del}

\newcommand{\unset}{\star}
\newcommand{\wh}{\widehat}

\newcommand{\erdeg}{d_{\mathsf{B}}}

\title{Subgraph Freeness Testing with Online Erasures \\ via Fast Maker--Breaker Games\thanks{To appear at the 18th Innovations in Theoretical Computer Science (ITCS 2027).}}
\author{
    \and \normalsize Steve Choi\thanks{University of Waterloo, \texttt{steve.choi@uwaterloo.ca}.}
    \and \normalsize Ephraim Linder\thanks{Boston University, \texttt{\{ejlinder,sofya,zavyalov\}@bu.edu}.}
    \and \normalsize Sofya Raskhodnikova\footnotemark[3]
    \and \normalsize Anatoly Zavyalov\footnotemark[3]
}
\date{\today}

\begin{document}
\pagenumbering{gobble}

\maketitle
\begin{abstract}
We initiate the study of graph property testing with \emph{online
erasures}, adapting to graphs the online adversarial model of
Kalemaj, Raskhodnikova, and Varma (\emph{Theory of Computing}, 2023). We focus on $H$-freeness in the dense-graph model, a canonical problem in property testing, where the goal is to distinguish graphs containing no copy of a fixed graph $H$ from those that are far from this property. A tester in our model
makes adjacency queries to pairs of nodes;  after each answer, the adversary may adaptively erase up to $t$ pairs based on the interaction so far. We investigate the query complexity of $H$-freeness testing as a function of the erasure budget $t$. For testing with one-sided error, rejecting an input requires
finding a copy of $H$, leading naturally to a biased $(1:t)$
Maker--Breaker game in which Maker seeks to construct $H$ by claiming one edge per move against a Breaker that claims $t$ edges per move. This
connection raises a new question for positional games: how quickly can
Maker build a specified target graph $H$ as a function of Breaker's bias $t$?

We introduce a new structural graph parameter, \emph{fusibility}
$\zeta(H)$, and prove that Maker can construct $H$ in
$O(t^{\zeta(H)})$ moves in the $(1:t)$ game on a sufficiently large complete graph.
We use this result to obtain an online-erasure-resilient tester for $H$-freeness with one-sided error making $O(t^{\zeta(H)})$ queries.
 We complement our upper bounds with new lower-bound techniques for fast
biased Maker--Breaker games, yielding tight winning-time bounds for
several graph families and a general lower bound of $\Omega(t^{m_2(H)-1})$ moves, where $m_2(H)$ is the maximum
$2$-density.
These lower bounds port directly to the setting of testing with one-sided error.
For two-sided error, we obtain a
constant-query tester for every fixed bipartite graph $H$ and an
$\Omega(t)$ lower bound on the query complexity for every non-bipartite $H$.

Overall, our work opens a new direction
in
positional
games, motivated by online-erasure-resilient testing: studying winning time in biased Maker--Breaker games for building specified graphs rather than only
the conditions under which
Maker can win.

\end{abstract}

\newpage

\tableofcontents

\newpage
\pagenumbering{arabic}
\setcounter{page}{1}

\section{Introduction}
In many contexts, the information available about a network changes while the network is being examined. Such changes may be strategic: graph-based techniques have long been used for financial fraud detection \cite{Zhu21} and criminal-network analysis \cite{DujinKS14}, settings in which the underlying networks constantly adapt in response to scrutiny or disruption.
More generally, the evolution of an observed system may be difficult to model precisely, making a worst-case adversarial formulation attractive.
Since repeated queries to a network are often prohibitive due to financial or practical reasons, algorithms that make only a sublinear number of queries with respect to network size are desirable.
To address this scenario, we initiate
the study of graph property testing in a setting where information about the input graph may become unavailable as the tester runs.

We model this phenomenon as querying an input graph in the presence of an adversary that obscures the existence of some edges after answering each query. Our sublinear-time algorithms make adjacency queries via an adversarial online-erasure oracle, which can erase up to $t$ edges after answering each query, adapting its erasures based on the interaction so far.
The tester is not informed which edges have been erased; it discovers an erasure only if it subsequently queries the corresponding edge, in which case the oracle returns $\perp$.
This framework is the graph analogue of the online adversarial model introduced by Kalemaj, Raskhodnikova, and Varma \cite{KalemajRV23} and
studied in a growing line of work \cite{MinzerZ24,BenEliezerKMR26,KelmanLR25,WestoverYZ2025,AroraKM25,KelmanMZ26,KelmanMNR26} on testing  properties of sequences (like sortedness and being Lipschitz) and algebraic properties of functions. Our investigation extends this model to graphs.

We focus on testing subgraph freeness in the dense-graph model, a canonical problem in graph property testing, and develop, in this setting, the connection between online-erasure-resilient testing and Maker--Breaker games observed in \cite{KalemajRV23,BenEliezerKMR26}.
Subgraph-freeness testing dates back to the foundational work on property testing in the dense-graph model \cite{GoldreichGR98} and has deep connections to graph-removal lemmas and Szemerédi's regularity lemma \cite{AlonFKS00,Alon02,Fox11}. For a specified pattern graph $H$, the input graph $G$ is called {\em $H$-free} if no subgraph of $G$ is isomorphic to $H$. An {\em online-erasure-resilient tester} for $H$-freeness has adjacency-query access to an input graph $G$ via an online-erasure oracle; it has to accept with probability at least 2/3 if $G$ is $H$-free  and reject with probability at least 2/3 if $G$ is far from being $H$-free. The tester has one-sided error if it always accepts all $H$-free graphs. One-sided error testers are particularly natural in the setting of detecting anomalies because they must find a witness in the form of a subgraph isomorphic to~$H$.

This witness-finding perspective leads naturally to Maker--Breaker games, a well-studied class of positional games (see, e.g., the textbooks \cite{Beck11,HefetzKSS14}). They are specified by a set of board elements and a family of winning sets. Maker and Breaker alternately claim previously unclaimed elements of the board; Maker moves first; she wins by claiming every element of some winning set, whereas Breaker aims to prevent this. In the biased \((1:t)\) version, Maker claims one element per turn and Breaker claims \(t\). For the graph problems we consider, the board consists of the edges of a complete graph and the winning sets correspond to copies of a target subgraph \(H\).
A fast winning strategy for Maker is a prerequisite for a query-efficient one-sided-error tester, but the tester faces additional challenges that are absent from the corresponding Maker--Breaker game.
First, Maker observes Breaker's moves, whereas an online-erasure-resilient tester does not know which edges the adversary has erased. Second, in the graph-building Maker--Breaker games relevant to us, the board is the edge set of a complete graph, whereas a property tester operates on an arbitrary and initially unknown input graph.
A fast winning strategy for Maker is therefore necessary, though not sufficient, for obtaining a query-efficient one-sided-error tester.

Our work is the first to study fast winning strategies for building a specified
target graph $H$ in biased Maker--Breaker games.
The classical literature on Maker--Breaker games has focused primarily on determining when Maker has a winning strategy and, in biased games, on identifying the {\em threshold bias}, that is, the largest bias for which Maker can still win. For property testing, however, the speed of Maker's win is crucial: the number of Maker moves corresponds to the number of queries needed to expose a witness.
Fast winning strategies have been investigated for several classical games \cite{HefetzKSS09}, but have received considerably less attention than the question of whether Maker can win.
For general target graphs~$H$, Bednarska and {\L}uczak~\cite{BednarskaL00} characterized the threshold bias in the biased $H$-game,
but the corresponding winning-time question has been studied only in the unbiased game{, where $t = 1$}~\cite{FeldheimK08}.
Results combining bias and winning time are known for a limited collection of winning objectives, such as spanning trees~\cite{FerberHK12}, perfect matchings, and Hamilton cycles~\cite{MikalackiS18}.

To summarize, we initiate the study of graph property testing with online erasures, focusing on the query complexity of $H$-freeness testing as a function of the erasure budget $t$. The Maker--Breaker perspective leads us to investigate fast biased games---namely, how Maker's winning time depends on Breaker's bias $t$. More broadly, graph property testing motivates a new direction in the
theory of Maker--Breaker games: understanding the speed of winning in biased $H$-games, rather than only the conditions under which Maker can win.

\subsection{Our Results}\label{sec:results}

\textbf{Fast strategies in biased Maker--Breaker games.}
Motivated by the connection to online-erasure-resilient testing, we initiate the study of the following winning-time question for biased Maker--Breaker games on a large complete graph: for a fixed target graph $H$, how many moves does Maker need to build a copy of $H$ against a Breaker who claims $t$ edges per turn? We give upper and lower bounds on this winning time as a function of the bias $t$ and the structure of $H$.

Our upper bound
is based on a new graph parameter, which we call
\emph{fusibility} and denote by $\zeta$ (see \Cref{def:fusibility}).
The fusibility $\zeta(H)$ of a graph $H$ captures how efficiently $H$ can be assembled from smaller pieces by recursively decomposing it along a cut $V(H) = V_0 \sqcup V_1$ whose crossing edges form a union of disjoint stars,
with the centers of the stars in $V_0$. Roughly, the cost of assembling $H$ is the maximum cost incurred by one of the resulting components, except that a connected component on the side of $V_1$ incurs an additional unit cost if it has multiple leaves from the stars in the cut.

We give a Maker strategy for the biased $H$-game, where the fusibility of $H$ captures the exponent of the bias $t$ in the number of moves needed by Maker.
Specifically, we prove that, for
every $k$-node graph $H$, Maker can build a copy of $H$ in
$
O_k\left(t^{\zeta(H)}\right)
$
moves in the $(1:t)$ Maker--Breaker game on a clique $K_n$, provided that $n$ is a constant factor larger than $ t^{\zeta(H)+1}$.

\begin{theorem}
\label{thm:MB-fusibility-ub}
Fix $k\in\mathbb{N}$ and a $k$-node graph $H$ with fusibility
$\zeta(H)$. For every $t,n\in\mathbb{N}$ such that
$n\geq C_k t^{\zeta(H)+1}$, where $C_k$ is a sufficiently large constant,
Maker has a strategy in the $(1:t)$ Maker--Breaker game on the clique
$K_n$ to build
a copy of $H$ in $O_k(t^{\zeta(H)})$ moves.
\end{theorem}

Fusibility is quite different
from the density parameters that arise in Maker--Breaker games.
In particular, a central role in the classical theory is played by the maximum $2$-density (see \Cref{def:m2}), which is defined in terms of the number of nodes and edges in all subgraphs of $H$. The parameter $m_2(H)$ governs the threshold bias for the classical $H$-game: the threshold is $\Theta_H(n^{1/m_2(H)})$~\cite{BednarskaL00}.
The two parameters capture genuinely different features of a graph: $m_2(H)$ depends only on how dense the subgraphs of $H$ are, and two graphs with the same maximum 2-density can have different fusibility, even if they belong to the same graph family.
For example, for every integer $r\ge 3$, the bicliques $K_{2r-1,2r-1}$
and $K_{r+1,r^2-r+1}$
both have maximum $2$-density $r$, whereas their fusibilities are $2r-2$ and $r$, respectively.
Thus, fusibility contains structural information
not captured by~$m_2$.

\textbf{Lower bounds on the winning time.}
We complement our upper bound by showing that it is tight for some graph families: cycles, the 4-clique,
and bicliques $K_{2,k}$.
We start by observing that the result of \cite{BednarskaL00} that determines the bias threshold implies a general winning-time lower bound of
$\Omega_H\left(t^{m_2(H)-1}\right).$
This lower bound is tight for some graphs $H$ (e.g., the 3-cycle), but not in general. We improve on it by giving tailored lower bounds
for specific graphs. We prove that Maker needs $\Omega(t)$ moves to build a cycle and $\Omega(t^2)$ moves to build a $K_4$. Together with the corresponding fusibility upper bounds, these give tight $\Theta(t)$ and $\Theta(t^2)$ bounds, respectively. We also show that Maker needs $\Omega(kt)$ moves to build $K_{2,k}$, matching (for fixed $k$) the exponent of $t$ in the fusibility upper bound. Our bounds on the speed of Maker--Breaker $H$-games are summarized in \Cref{tab:mb-results}.

\begin{table}[t]
\centering
\begin{tabular}{|c|c||c|c|}
\hline
\textbf{Target $H$}
& \textbf{Fusibility $\zeta(H)$}
& \shortstack{\textbf{Maker moves}\\\textbf{upper bound}}
& \shortstack{\textbf{Maker moves}\\\textbf{lower bound}} \\

\hline
Cycle $C_k$
& $1$
& $O_k(t)$
& $\Omega(t)$ (\Cref{thm:mb-cycle-lb}) \\
\hline
Clique $K_4$
& $2$
& $O(t^2)$
& $\Omega(t^2)$ (\Cref{thm:mb-4clique-lb}) \\
\hline
Biclique $K_{2,k}$
& $1$
& $O_k(t)$
& $\Omega(kt)$ (\Cref{thm:mb-K_2_k-lb}) \\
\hline
General $H$
& $\zeta(H)$
& $O_H(t^{\zeta(H)})$
& $\Omega_H(t^{m_2(H)-1})$ (\Cref{thm:mb-general-lb}) \\
\hline
\end{tabular}
\caption{Bounds on the number of Maker moves needed to build
various target graphs in $(1:t)$ Maker--Breaker games, together with their fusibility.
Upper bounds follow from \Cref{thm:MB-fusibility-ub}. In contrast, the tight lower bounds for $C_k$ (for $k \geq 3$), $K_4$, and $K_{2,k}$ improve on the general bound in \Cref{thm:mb-general-lb}.
}
\label{tab:mb-results}
\end{table}

\textbf{Online-erasure-resilient testing of $H$-freeness.} Erasure-resilient property testing for graphs is formally defined in \Cref{def:online-tester}.
As we discussed, a fast Maker strategy does not immediately yield a tester: Maker sees Breaker's moves and plays on a complete graph, whereas the tester neither sees the adversary's erasures nor knows the input graph in advance. Nevertheless, we show that our fusibility-based strategy can be adapted to this setting. For every fixed graph $H$ and proximity parameter $\eps$, we obtain a $t$-online-erasure-resilient tester for $H$-freeness with one-sided error using
$O_{\eps,H}(t^{\zeta(H)})$ queries (\Cref{thm:fusible-freeness-testing}).

The lower bound connection is more direct. If Maker needs at least $q(t)$ moves to build $H$ in the $(1:t)$ game on $K_n$, then, for every
$\eps\in(0,\frac{1}{2(\chi(H)-1)})$, where $\chi(H)$ is the chromatic number of $H$, every $t$-online-erasure-resilient
$\eps$-tester for $H$-freeness with one-sided error needs at least
$q(t)$ queries (\Cref{obs:mb-tester-queries}). Thus, all of our
Maker--Breaker lower bounds port directly to testing with one-sided error, yielding a general lower bound of
$\Omega_H(t^{m_2(H)-1})$ queries, as well as lower bounds of
$\Omega(t)$ for $C_k$-freeness, $\Omega(t^2)$ for $K_4$-freeness,
and $\Omega(kt)$ for $K_{2,k}$-freeness. Together with our upper
bound, this gives tight dependence on $t$ for cycles, $K_4$, and,
for fixed $k$, for $K_{2,k}$.

Allowing two-sided error leads to a qualitatively different picture.
For every fixed bipartite graph $H$, we give a nonadaptive
$t$-online-erasure-resilient $\eps$-tester for $H$-freeness using
$O(1/\eps)$ queries (\Cref{thm:2sided-bipartite}).
The tester simply estimates the edge
density: an $H$-free graph has $o(n^2)$ edges, whereas a graph that is
$\eps$-far from $H$-free has at least $\eps\binom{n}{2}$ edges.
For non-bipartite graphs, in contrast, the query complexity must depend
on the erasure budget even for constant proximity. We prove that, for
every non-bipartite graph $H$, every $t$-online-erasure-resilient
$\frac{1}{4\chi(H)}$-tester for $H$-freeness with two-sided error requires
$\Omega(t)$ queries (\Cref{thm:subgraph-freeness-lb}).
Note that this gives a separation between one-sided error and two-sided error testing for even-length cycles and bicliques: they are testable with $O(1/\eps)$ queries with two-sided error, but require $\Omega(t)$ and $\Omega(kt)$ queries for $C_k$ and $K_{2,k}$, respectively, for one-sided error testing.

\subsection{Our Techniques}\label{sec:techniques}
\begin{figure}[t]
\vspace{-2em}
\centering
\resizebox{0.6\linewidth}{!}{\begin{tikzpicture}[
    x=1cm,y=0.8cm,
    vertex/.style={
        circle,draw=black,fill=white,
        inner sep=0pt,minimum size=2.3mm
    },
    bluevertex/.style={
        circle,draw=black,fill=blue!60,
        inner sep=0pt,minimum size=2.3mm
    },
    anchorvertex/.style={
        circle,draw=black,fill=red!75,
        inner sep=0pt,minimum size=2.3mm
    },
    rootvertex/.style={
        circle,draw=orange!80!black,fill=yellow!55,
        very thick,inner sep=0pt,minimum size=2.6mm
    },
    graphedge/.style={black,thick},
    componentoutline/.style={brown!75!black,dashed,thick}
]

\fill[blue!7,rounded corners=7pt] (-0.8,0) rectangle (5.8,5.2);
\draw[blue!45,rounded corners=7pt] (-0.8,0) rectangle (5.8,5.2);

\fill[yellow!10,rounded corners=7pt] (6.6,0) rectangle (12,5.2);
\draw[yellow!65!orange,rounded corners=7pt] (6.6,0) rectangle (12,5.2);

\draw[dashed,very thick] (6.2,-0.1) -- (6.2,5.5);

\node[font=\LARGE] at (-0.2,4.6) {$V_0$};
\node[font=\LARGE] at (11.5,4.6) {$V_1$};

\node[vertex]     (u1) at (1.25,4.35) {};
\node[vertex]     (u2) at (0.55,3.55) {};
\node[vertex]     (u3) at (1.95,3.55) {};
\node[vertex]     (u4) at (1.15,2.75) {};
\node[vertex]     (u5) at (2.50,2.20) {};
\node[vertex]     (u6) at (1.05,1.85) {};
\node[vertex]     (u7) at (2.75,1.30) {};
\node[vertex]     (u8) at (1.55,0.65) {};
\node[vertex]     (u9) at (3.10,0.55) {};

\node[rootvertex] (r)  at (0.5,1.45) {};
\node[font=\Large,anchor=east] at (0.30,1.45) {$r$};

\node[anchorvertex] (a) at (4.85,3.70) {};
\node[anchorvertex] (b) at (4.40,2.20) {};
\node[anchorvertex] (c) at (4.70,1.00) {};

\node[font=\Large,anchor=south west] at (a) {$a_v$};

\draw[graphedge] (u1)--(u2);
\draw[graphedge] (u1)--(u3);
\draw[graphedge] (u2)--(u3);

\draw[graphedge] (u3)--(u4);
\draw[graphedge] (u4)--(u5);
\draw[graphedge] (u4)--(u6);
\draw[graphedge] (u5)--(u6);

\draw[graphedge] (r)--(u4);
\draw[graphedge] (r)--(u6);
\draw[graphedge] (r)--(u8);

\draw[graphedge] (u6)--(u8);
\draw[graphedge] (u5)--(u7);
\draw[graphedge] (u7)--(u8);
\draw[graphedge] (u7)--(u9);
\draw[graphedge] (u8)--(u9);

\draw[graphedge] (u3)--(a);
\draw[graphedge] (a)--(b);
\draw[graphedge] (u5)--(b);
\draw[graphedge] (u7)--(b);
\draw[graphedge] (b)--(c);
\draw[graphedge] (u9)--(c);

\node[bluevertex] (p1) at (7.55,4.00) {};
\node[vertex] (p2) at (8.50,4.45) {};
\node[vertex] (p3) at (9.45,4.10) {};
\node[vertex] (p4) at (9.35,3.30) {};
\node[vertex] (p5) at (8.35,3.20) {};

\draw[graphedge] (p1)--(p2);
\draw[graphedge] (p2)--(p3);
\draw[graphedge] (p3)--(p4);
\draw[graphedge] (p4)--(p5);
\draw[graphedge] (p5)--(p1);

\draw[graphedge] (a)--(p1);
\node[font=\Large,anchor=south east] at (p1) {$v$};

\draw[componentoutline,rounded corners=16pt]
    (7.05,3.00)
    .. controls (6.90,3.85) and (7.00,4.60) .. (8.20,4.82)
    .. controls (9.55,5.02) and (9.95,4.35) .. (9.88,3.25)
    .. controls (9.84,2.78) and (8.00,2.68) .. cycle;

\node[font=\Large,text=brown!80!black] at (10.35,4.40) {$C_1$};

\node[bluevertex] (q1) at (7.45,1.9) {};
\node[vertex] (q2) at (8.35,2.2) {};
\node[vertex] (q3) at (9.25,1.9) {};
\node[vertex] (q4) at (9.15,1.1) {};
\node[bluevertex] (q5) at (8.35,0.7) {};
\node[bluevertex] (q6) at (7.45,1) {};
\node[vertex] (q7) at (8.25,1.5) {};

\draw[graphedge] (q1)--(q2);
\draw[graphedge] (q2)--(q3);
\draw[graphedge] (q3)--(q4);
\draw[graphedge] (q4)--(q5);
\draw[graphedge] (q5)--(q6);
\draw[graphedge] (q6)--(q1);

\draw[graphedge] (q2)--(q7);
\draw[graphedge] (q7)--(q4);
\draw[graphedge] (q7)--(q6);

\draw[graphedge] (b)--(q1);
\draw[graphedge] (b)--(q6);
\draw[graphedge] (c)--(q5);

\draw[componentoutline,rounded corners=16pt]
    (7.00,0.35)
    .. controls (6.82,1.00) and (6.88,2.35) .. (8.00,2.55)
    .. controls (9.30,2.75) and (9.72,2.10) .. (9.68,1.00)
    .. controls (9.62,0.28) and (8.00,0.08) .. cycle;

\node[font=\Large,text=brown!80!black] at (10.20,0.40) {$C_2$};

\end{tikzpicture}}
\caption{An illustration of the definition of fusibility and Maker's recursive strategy that motivates it. The red nodes are anchors, the blue nodes are ports, and $r$ is the root. Component $C_1$ has a single port, so it is built by a recursive call to $C_1$ rooted at $v$; component $C_2$ has multiple ports, so Maker creates reservoirs for all of them.}
\label{fig:maker-recursive-strategy}
\end{figure}
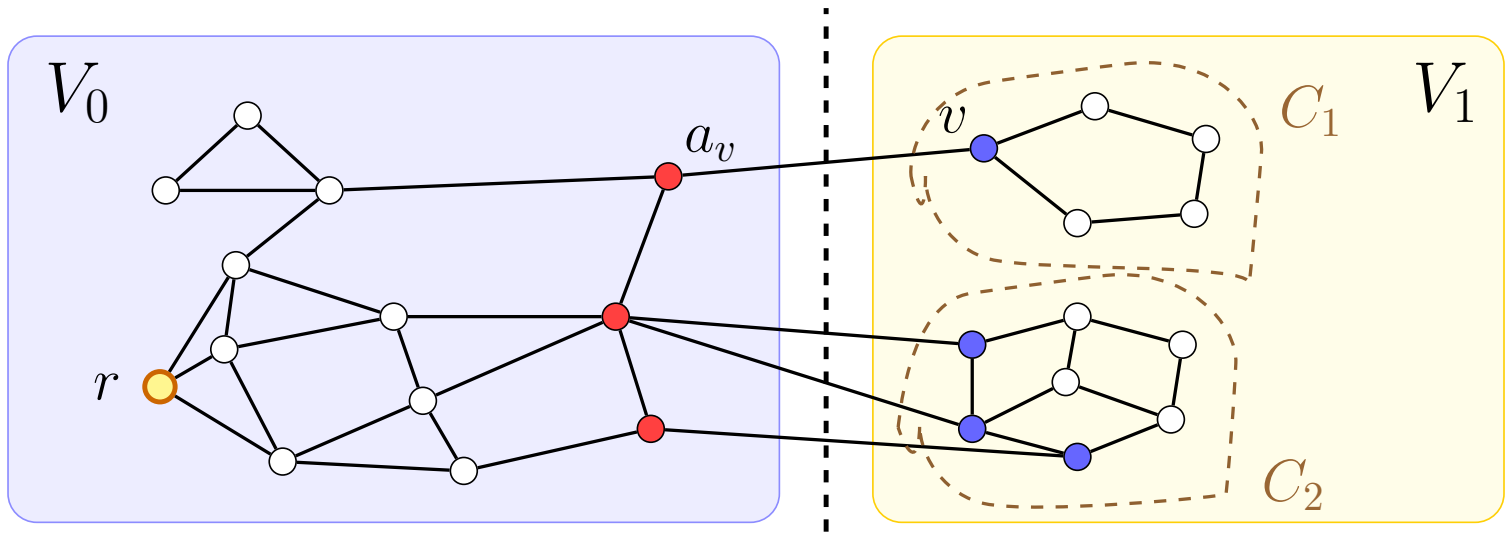

\textbf{A fast Maker--Breaker strategy based on fusibility.}
Our fusibility-based Maker strategy for building $F$ in $O(t^{\zeta(F)})$ moves is very different from the  strategy that was shown by \cite{BednarskaL00} to be nearly optimal in the context of studying the threshold bias, which picks a random unclaimed edge at every move.
Our strategy builds a graph $F$ (in the context of Maker--Breaker games, $F$ should be thought of as a subgraph of the target graph $H$) by mapping each node $v$ of $F$ to a node $\wh v$ of the host clique $K_n$  and, for each edge $\{u,v\}$ of $F$, claims the corresponding edge  $\{\wh u,\wh v\}$.
At a high level, the strategy works as follows. Suppose we partition $V(F)=V_0\sqcup V_1$ so that every node of $V_1$ has at most one neighbor in $V_0$. Maker first  recursively builds $F[V_0]$. We call nodes of $V_0$ adjacent to $V_1$ \emph{anchors} and
nodes of $V_1$ adjacent to
$V_0$ \emph{ports}. By definition, each port $v$ is adjacent to one anchor, denoted $a_v$. Consider a connected component $C$ of $F[V_1]$. If $C$ has no port, Maker builds $C$ recursively. If $C$ has a single port $v$,
Maker claims a new edge from $\wh a_v$, makes its other endpoint the image $\wh v$ of $v$, and then recursively builds $C$, starting from the already constructed node $v$.
To keep track of such a prescribed starting node in recursive calls, our definition of fusibility allows a graph to have one distinguished \emph{root}.

If $C$ has at least two ports, Maker instead prepares a \emph{reservoir} for each of them. To create a reservoir for a port $v$, Maker repeatedly claims edges from the image $\wh a_v$ of its anchor $a_v$ to previously unused nodes and collects their other endpoints into its reservoir. Each reservoir is larger by a factor $\Theta(t)$ than the number of moves needed for the recursive construction of $C$. Maker then recursively builds $C$, with the additional requirement that the image of every port $v$ of $C$ must be chosen from its reservoir. The extra factor of $\Theta(t)$ needed for the reservoirs motivates the additional unit in fusibility assigned to components with multiple ports.

The definition of fusibility (\Cref{def:fusibility}) optimizes over all such Maker strategies by taking the minimum of the resulting exponent over all possible partitions $(V_0,V_1)$. See \Cref{fig:maker-recursive-strategy} for an illustration of the definition of fusibility and Maker's strategy.

\textbf{Lower bounds for fast Maker--Breaker games.}
Proving winning-time lower bounds requires more than showing that Maker must first build many copies of a smaller graph. For instance, although building a single triangle requires $\Omega(t)$ moves, this cost cannot be charged separately for every triangle: after spending $O(t)$ moves building a reservoir around one node, Maker can create $\Omega(t)$ edge-disjoint triangles in only $O(t)$ further moves. Thus, even if building $K_{k+1}$ forces Maker to create many copies of $K_k$, a lower bound for $K_k$ does not easily imply a lower bound for $K_{k+1}$. A second natural approach is for Breaker to eliminate partial copies of the target graph as they get closer to completion. This works for cycles, where during the first $O(t)$ moves Breaker can afford to eliminate every potential completion, but for denser graphs a single Maker move can create too many dangerous configurations at once.

Our $K_4$ lower bound  addresses this difficulty by focusing on an intermediate configuration that Breaker can permanently block with a single edge, and controls how many such configurations Maker can create by claiming a new edge. Rather than chasing all partial $K_4$'s, Breaker acts whenever Maker completes a 4-cycle: it claims one of the available diagonals and thus prevents the four nodes of the 4-cycle from forming a $K_4$. The obstacle is that a new Maker edge $\{u,v\}$ can complete as many as $d(u)d(v)$ different 4-cycles, potentially far exceeding Breaker's budget. We proactively spend part of that budget, claiming edges from the endpoints of each new Maker edge toward nodes of largest degree in Maker's current graph. We use a charging argument to show that, for the first $O(t^2)$ moves, every edge $\{u,v\}$ that Maker claims satisfies $d(u)d(v)=O(t)$. Consequently, Breaker can afford to block every newly created 4-cycle, yielding our tight $\Omega(t^2)$ bound. Our biclique lower bound further develops the approach of eliminating edges to high-degree nodes in Maker's graph.

Finally, to prove our lower bound on the winning time in terms of $m_2(H)$ for general $H$, we adapt to the $(1:t)$ game the argument of Feldheim and Krivelevich~\cite{FeldheimK08} for unbiased games that relates the number of moves to the size of the board required for winning. We then apply the threshold bias bound from \cite{BednarskaL00}.

\textbf{From fusibility-based Maker--Breaker strategies to online-erasure-resilient testing.}
Two main obstacles for converting a Maker strategy for $H$ into an online-erasure-resilient $H$-freeness tester are that Maker sees Breaker's moves, whereas the tester learns the graph only through queries; and that Maker plays on $K_n$, whereas the tester must handle an arbitrary dense graph.

A natural approach to address these issues is to construct a {\em nonadaptive} Maker strategy---that is, a strategy whose moves depend only on its random coins, and not on the board state\footnote{If Maker attempts to claim an edge already claimed by Breaker, she forfeits the turn and the game continues.}. One might hope that if $G$ is $\eps$-far from $H$-free, then repeatedly running the nonadaptive strategy and using its moves as queries to $G$ will yield a copy of $H$ in $G$ with constant probability. However, this approach has two major issues: First, the copy of $H$ claimed by the nonadaptive strategy need not be uniform in $K_n$, and thus repeatedly running the strategy may not yield a copy of $H$ in $G$. Second, except for the first simulation of the nonadaptive strategy, the graph $G$ contains erasures from previous simulations, and hence the guarantees of the nonadaptive strategy may not hold.

We overcome both of these issues by proving a general transformation from {\em oblivious} Maker strategies to testers. Informally, an oblivious strategy is nonadaptive and fixes in advance a copy of $H$ in $K_n$ that it plans to claim (i.e., only as a function of its random coins).
{We adapt our fusibility-based strategy into an oblivious strategy as follows:}
in each round, the tester simulates the fusibility-based strategy under a uniformly random permutation of $K_n$; the prescribed copy of $H$ is therefore uniformly random, so if $G$ is $\eps$-far from $H$-free, it lies in $G$ with sufficiently large probability.  Moreover, the strategy's queries are marginally uniform, so a union bound shows that with high probability no query hits an edge erased in an earlier round.
See \Cref{sec:fusibility-freeness} for details.

\subsection{Comparison to additional prior work}\label{sec:prior-work}

The most closely related work is discussed above.
Here we briefly mention additional results that place our contributions in the broader literature.

\textbf{Testing $H$-freeness and the dense-graph model.}
In the standard dense-graph model, one-sided error testing of $H$-freeness is closely tied to graph-removal bounds. For every fixed $H$, the property is testable with query complexity depending only on $\eps$, and Alon~\cite{Alon02} showed that this query complexity is polynomial in $1/\eps$ if and only if $H$ is bipartite. Fox \cite{Fox11} substantially improved the quantitative upper bound for non-bipartite $H$. While $H$-freeness is well understood from the perspective of testability in the standard model, our work is the first to study it in the presence of online erasures. More generally, the dense-graph model of property testing has been extensively investigated and continues to generate interest, with recent work developing new quantitative and structural approaches \cite{BlaisS24,GishbolinerKS24,BlaisS25,CareniniSY26}.
Our work brings online erasures into this setting, studying dense-graph property testing when the input may be adaptively obscured during the tester's execution.

\textbf{Erasure-resilient property testing.}
Erasure-resilient graph property testing has been studied by Levi et al.~\cite{LeviPRV22}, but only in the model with {\em offline} erasures, introduced by
Dixit et al.~\cite{DixitRTV18}, where the erased locations are fixed before the tester starts. An additional point of difference with our work is that \cite{LeviPRV22} only look at the sparse graph model, where graphs are represented by adjacency lists. Graph property testing has not been studied in the model of \cite{KalemajRV23} with {\em online} erasures.

\textbf{Maker--Breaker games.}
In addition to results on building a general graph $H$ in Maker--Breaker games discussed above \cite{BednarskaL00,FeldheimK08}, there is work on attaining specific graphs $H$. For example,
Peke\v{c}~\cite{Pekec96} and Gebauer~\cite{Gebauer12} studied how quickly Maker can build cliques in the unbiased Maker--Breaker game. Gebauer also considered clique games with unequal biases, but the winning-time result is for the unbiased game.
However, efficient strategies for building fixed target graphs in biased games have not been investigated before.

\subsection{Open Questions}\label{sec:open}

\textbf{Winning time in $(1:t)$ Maker--Breaker games.}
The most fascinating and immediate open question left by our work is to close the gap between the
bounds on the number of Maker moves needed to win, shown in the last row of \Cref{tab:mb-results}. We proved that, for general target graphs $H$, the exponent of $t$ in the number of moves is between $m_2(H)-1$ and fusibility $\zeta(H)$. An interesting special case is that of $k$-cliques, where
$m_2(K_k)=\frac{k+1}{2}$ and $\zeta(K_k)=k-2$ and thus
the exponent is between $\frac{k-1}2$ and $k-2$. We settled it at $\zeta(K_k)=k-2$ for $k\in\{3,4\}$, but it is open for $k\geq 5$.

\textbf{Board size versus winning time in $(1:t)$ Maker--Breaker games.}
Our fast Maker strategy builds a graph $H$ in $O_H(t^{\zeta(H)})$ moves on an $n$-clique provided $n=\Omega_H(t^{\zeta(H)+1})$, where $\zeta(H)$ is the fusibility of $H$. On the other hand, the threshold-bias result of Bednarska and {\L}uczak~\cite{BednarskaL00} implies that Maker can win
once $n=\Omega_H(t^{m_2(H)})$, where $m_2(H)$ is
the maximum $2$-density of $H$ (see \Cref{def:m2}). The Maker strategy underlying their upper bound is very different from ours: Maker claims a uniformly random available edge on each turn.
On a threshold-size board, the bound on the length
of the game gives a winning time of
$O_H(t^{2m_2(H)-1})$ for their strategy. This raises the question of how Maker's
optimal winning time depends on the board size $n$ between these two
regimes. In particular, can an $O_H(t^{\zeta(H)})$-move win be achieved
already at the threshold board size, or is there an inherent tradeoff
between board size and winning time?

We give a couple of specific examples. For $K_3$, we have $m_2(K_3)=2=\zeta(K_3)+1$, so our strategy already
achieves an $O(t)$-move win\footnote{Interestingly, although our strategy uses only $O(t)$ nodes, it could not succeed if Breaker knew these nodes in advance: the threshold-bias bound of \cite{BednarskaL00} implies that Maker cannot win on a board of size $O(t)$. Thus, the larger board helps by allowing Maker to keep the nodes she will use unpredictable.}
at the threshold board size
$n=\Theta(t^2)$; a fast strategy with the same asymptotic guarantees
also follows from the classical work of Chv\'atal and
Erd\H{o}s~\cite{ChvatalE78}. For $K_4$, in contrast,
$m_2(K_4)=5/2<3=\zeta(K_4)+1$: \cite{BednarskaL00} gives a
win on the $n$-clique board with $n=\Theta(t^{5/2})$ in
$O(t^4)$ moves, while our strategy wins in $O(t^2)$ moves
when $n=\Omega(t^3)$.

\textbf{Two-sided-error lower bounds for online-erasure-resilient testing.}
For one-sided error, our Maker--Breaker lower bounds translate directly into lower bounds for testing; in particular, our $\Omega(t^2)$ winning-time lower bound for $K_4$ yields the same lower bound for testing $K_4$-freeness. Such a translation is impossible in general for two-sided error: for every fixed bipartite $H$, including bicliques, we give a two-sided tester using $O(1/\eps)$ queries, even though the corresponding Maker--Breaker winning time can grow with $t$. For non-bipartite $H$, we prove an $\Omega(t)$ two-sided-error lower bound by constructing hard YES and NO distributions, on positive and negative instances, respectively, that remain indistinguishable while the adversary prevents the tester from successfully querying a cycle. It remains open whether our $\Omega(t^2)$ Maker--Breaker lower bound for $K_4$ has an analogue for testing with two-sided error.  Our $K_4$ Breaker strategy keeps the graph of successfully queried pairs $K_4$-free for $O(t^2)$ queries, so it suffices to find hard YES and NO distributions that are indistinguishable on $K_4$-free query graphs.

\textbf{Property testing in the presence of more powerful online adversaries.}
Ben-Eliezer et al.~\cite{BenEliezerKMR26} considered two types of adversarial behavior: {\em fixed-rate} (originally proposed in \cite{KalemajRV23} and studied in our work) and {\em budget-managing}. A budget-managing adversary has more power than fixed-rate: it gets an allocation of $t$ erasures after each query is answered and can spend it later, at any point in the execution of the algorithm. It would be interesting to investigate the query complexity of testing $H$-freeness in the presence of a budget-managing adversary.

\section{Preliminaries}\label{sec:prelims}
Given $n\in\N$, we use $[n]$ to denote $\{1,\dots,n\}$. A subscript on asymptotic notation, as in $O_H(\cdot)$ or $\Omega_k(\cdot)$, indicates parameters on which the hidden constants may depend.

All graphs in this paper are undirected. For a graph $G$, let
$V(G)$ and $E(G)$ denote its vertex set and edge set, respectively. For $U\subseteq V(G)$, let $G[U]$ be the subgraph of $G$ induced by $U$.
For two graphs $H$ and $G$, with $|V(H)| \leq |V(G)|$, we say an injection $\phi \colon V(H) \to V(G)$ is an \emph{embedding} if $\phi(H)$ is a copy of $H$ in $G$.

A (graph) property $\cP$ is a set of graphs. An $n$-node graph $G$ is {\em $\eps$-far} from a property $\cP$ if at least $\eps \binom{n}{2}$
edge additions or deletions are required to obtain a graph in $\cP$ from $G$.

The following definitions for the online erasure model are adapted from \cite{KalemajRV23} for the case of input graphs represented by the adjacency matrix.
\begin{definition}[Online-erasure oracle]\label{def:oracle}
Let $t\in\N$. A \emph{$t$-online-erasure
oracle} $\cO$ for a graph $G$ is a randomized algorithm that answers queries to pairs $\{u,v\}\in\binom{V(G)}{2}$.
Initially, $\cO(\{u,v\})=1$ if $\{u,v\}\in E(G)$ and
$\cO(\{u,v\})=0$ otherwise. After answering each query, the oracle erases up to $t$ pairs $\{u,v\}$ by setting their values to $\perp$. All subsequent
queries to an erased pair are answered with $\perp$.
\end{definition}
\begin{definition}[Online-erasure-resilient $\eps$-tester]\label{def:online-tester}
Let $\eps\in(0,1)$ and $t\in \N$. A
\emph{$t$-online-erasure-resilient $\eps$-tester} for a graph property $\cP$ is a randomized
algorithm $\cA$ that accesses an input graph $G$ via a
$t$-online-erasure oracle. For every such oracle, if
$G\in\cP$, then $\cA$ accepts with probability at least $2/3$, and if
$G$ is $\eps$-far from $\cP$, then $\cA$ rejects with probability at
least $2/3$.
Tester $\cA$ has {\em one-sided error} if it always accepts every graph $G\in\cP$; it is {\em nonadaptive} if its queries to the oracle do not depend on previous query answers.
\end{definition}
The tester learns that a node pair has been erased only by querying it and receiving $\perp$. We often refer to the online-erasure oracle as the \emph{adversary}. The oracle's erasures may depend on the input graph, the interaction with the tester up to that point, and the tester's strategy, but not on
the tester's future random choices.

For an input graph $G$ and a target graph $H$, a \emph{copy of $H$ in $G$} is a subgraph of $G$ isomorphic to $H$. Graph $G$ is \emph{$H$-free} if it contains no copy of $H$.
The following graph removal lemma is essential for testing subgraph freeness.
\begin{lemma}[Graph Removal Lemma \cite{AlonDLRY94,Alon02}]
\label{lem:graph-removal-lemma}
Let $H$ be a graph on $k$ nodes. For every $\eps\in(0,1)$, there exists a constant $\delta=\delta(\eps,H)>0$ such that every $n$-node graph $G$ that is $\eps$-far from being $H$-free contains at least $\delta n^k$ embeddings of $H$ into $G$.
\end{lemma}

\section{A fast Maker--Breaker strategy based on fusibility}\label{sec:fusibility-MB}

In this section, we define the fusibility $\zeta(H)$ of a graph $H$ and give our
Maker strategy, which builds the target graph $H$ using $O(t^{\zeta(H)})$ moves in a $(1:t)$ Maker--Breaker game played on
a large clique.

\subsection{Graph fusibility}\label{sec:fusibility}

We start by defining fusibility and illustrating the definition on several specific graph families. See \Cref{sec:techniques} for an intuitive explanation of how fusibility arises in our Maker strategy.

\begin{definition}[Fusibility]
\label{def:fusibility}
Let $F$ be a graph and let $r\in V(F)\cup\{\unset\}$, where $r=\unset$ means that $F$ has no root. We recursively define $\zeta(F,r)$, the \emph{fusibility of $F$ rooted at $r$}.

\emph{Base case.}
If $|V(F)|=1$, then $\zeta(F,r):=0$.

\emph{Recursive step.}
Suppose $|V(F)|\ge2$. A \emph{split} of $(F,r)$ is a partition $V(F)=V_0\sqcup V_1$ into nonempty sets such that
\begin{enumerate}
    \item[(F1)] if $r\neq\unset$, then $r\in V_0$; and
    \item[(F2)] every node in $V_1$ has at most one neighbor in $V_0$.
\end{enumerate}
The nodes of $V_0$ adjacent to $V_1$ are called {\em anchors}; the nodes of $V_1$ adjacent to $V_0$ are called {\em ports}.
Let $\cC(V_1)$ denote the set of connected components of $F[V_1]$. For each $C\in\cC(V_1)$, let $P_C$ be the set of ports in $C$,
and let $r_C:=u$ if $P_C=\{u\}$ and $r_C:=\unset$ otherwise.
Thus, $C$ gets a root when it has a unique port.
For a statement $S$, let $\ind[S]$ denote its indicator.
Define $\zeta(F):=\zeta(F,\unset)$, where
\[
\zeta(F,r):=
\min_{\text{splits }(V_0,V_1)}
\max\left\{
    \zeta(F[V_0],r),
    \max_{C\in\cC(V_1)}
    \left(\zeta(C,r_C)+\ind[|P_C|\ge2]\right)
\right\}.
\]
\end{definition}
Observe that, whenever $|V(F)|\ge2$, a split always exists: if $r\neq\unset$, one can take $V_0=\{r\}$; otherwise, $V_0$ can be any singleton.

Some simple examples help illustrate \Cref{def:fusibility}. Every forest $F$ has $\zeta(F)=0$. To see this, one can repeatedly take a single node as $V_0$, choosing the root when one is specified.  Each component on the
side $V_1$ has at most one port,
so the $+1$ term is never incurred. Conversely, a graph of fusibility $0$ cannot contain a cycle. Thus, $\zeta(F)=0$ iff $F$ is a forest.

Every cycle $C_k$ has $\zeta(C_k)=1$.
Take $V_0$ to consist of
one node. The remaining nodes induce a path, which has fusibility $0$, but its two endpoints are both ports,
triggering the $+1$ term.

For cliques, $\zeta(K_k)=k-2$ for all $k\ge 2$. Indeed, condition~(F2) forces $V_0$ to consist of a single node: otherwise, each node in $V_1$ would have at least two neighbors in $V_0$. For $k\ge 3$, the remaining graph is $K_{k-1}$ and has at least two ports,
so $\zeta(K_k)=\zeta(K_{k-1})+1$. Starting from $\zeta(K_2)=0$ gives $\zeta(K_k)=k-2$.

For complete bipartite graphs, $\zeta(K_{a,b})=\min\{a,b\}-1$. To see this, assume $a\le b$ and take $V_0$ to consist of one node from the side of size $a$. The remaining graph is $K_{a-1,b}$, and all $b$ nodes on the other side of $K_{a,b}$ are ports,
contributing $+1$. Repeating this process eventually leaves $K_{1,b}$, which is a tree and hence has fusibility $0$, giving $\zeta(K_{a,b})\le a-1$.
Conversely, condition~(F2) allows any split to place at most one node from each side of the bipartition in $V_0$ while leaving nodes from both sides in $V_1$. Moreover, the component induced by $V_1$ then has at least two
ports
and therefore incurs the $+1$ term. Thus, each recursive level can reduce the smaller side of the biclique by at most one, so reaching a forest requires at least $a-1$ levels.

\subsection{Fast Maker strategy based on fusibility}\label{sec:MB-strategy}
In this section, we prove \Cref{thm:MB-fusibility-ub}, which shows that for
every $k$-node graph $H$, Maker has a strategy to build $H$ in $O_k(t^{\, \zeta(H)})$ moves in a $(1:t)$ Maker--Breaker game played on a large clique.

\begin{proof}[Proof of \Cref{thm:MB-fusibility-ub}]

We begin with
a claim that allows Maker to have an ample supply of nodes in $K_n$ with few incident Breaker edges.
For a node $x \in V(K_n)$, define $\erdeg(x)$ as the \emph{Breaker degree} of $x$, i.e., the degree of $x$ in the graph of edges claimed by Breaker.

\begin{claim}
\label{clm:pruning}
Let $X \subseteq V(K_n)$. Suppose that, at some point in the game,
$\erdeg(x) \leq D$ for every $x\in X$. If Maker subsequently makes $q$ moves, then, after these moves, there are at least $|X|/2$ nodes $x \in X$ such that $\erdeg(x) \leq D + 4tq/|X|$.
\end{claim}
\begin{proof}
During the $q$ Maker moves, Breaker claims at most $tq$ edges, increasing $\sum_{x \in X} \erdeg(x)$ by at most $2tq$. So, at most $|X|/2$ nodes $x \in X$ have $\erdeg(x)$ increase by at least $4tq/|X|$, as desired.
\end{proof}

We repeatedly use \Cref{clm:pruning} as follows: Suppose that $|X| = \Omega_k(t^{s})$, every node in $X$ has $\erdeg(x) = O_k(t)$ at some point in the game, and Maker then makes $O_k(t^s)$ moves. After these moves, there are still at least $|X|/2$ nodes in $X$ that have Breaker degree $O_k(t)$.

We now explain and analyze the recursive strategy used by Maker. She
constructs a copy of a graph $F$ in $K_n$ by assigning each
node $v\in V(F)$ a distinct \emph{image} $\wh v\in V(K_n)$ and claiming
the edge $\{\wh u,\wh v\}$ for every $\{u,v\}\in E(F)$. Recursive
calls start from the current state of the game: some nodes of $K_n$ may already be used as images, and some nodes of $F$ may be required
to have their images chosen from specified candidate sets. Call a node of
$K_n$ \emph{used} if it has already been assigned as an image, and
\emph{unused} otherwise. In the top-level call, explained after the following lemma, all nodes are unused and
every node of $H$ has $V(K_n)$ as its candidate set.

\begin{lemma}
\label{lem:recursive-strat}
There is a sufficiently large constant $A$ depending only on $k$ such that the following holds. Let $F$ be an
$m$-node graph, where $m \in[k]$, with root $r \in V(F) \cup \{\unset\}$, and let $\zeta = \zeta(F, r)$. For every $v \in V(F) \setminus \{r\}$, suppose there is a candidate set $X_v \subseteq V(K_n)$ of at least $A^m t^{\zeta+1}$ currently unused nodes,
such that $\erdeg(x) = O_k(t)$ for all $x \in X_v$. Additionally, suppose the following holds: if $r\neq \star$ then its image $\wh r$ in $K_n$ is fixed and has $\erdeg(\wh r)=O_k(t)$.

Then, Maker has a strategy with $O_k(t^\zeta)$ moves that constructs
a copy of $F$ in $K_n$, maintaining the assignment $r\mapsto \wh r$ and mapping each $v\neq r$ to a node in $X_v$.

Moreover, whenever Maker fixes the image of a new node, its Breaker degree is $O_k(t)$.
\end{lemma}
\begin{proof}[Proof of \Cref{lem:recursive-strat}]
We proceed by induction on $m = |V(F)|$.

If $m = 1$, then there are no edges to claim. If $r \neq \unset$, then the image of $r$ is already fixed. If $r = \unset$, Maker selects any node of the candidate set as the image of the only node in $V(F)$.

Now suppose $m \geq 2$.
Let $(V_0, V_1)$ be a split attaining the minimum in the definition of $\zeta(F, r)$.

\textbf{Maker strategy.}
Throughout the game, before Maker chooses nodes from a candidate set or uses it in a recursive call, she prunes the set by discarding its nodes whose Breaker degree exceeds the $O_k(t)$ bound of \Cref{clm:pruning} and removing used nodes.
Maker first recursively builds $F[V_0]$. She then processes the
connected components
of $F[V_1]$ one at a time.

Fix a component $C$ of $F[V_1]$, and recall from \Cref{def:fusibility} that $P_C$ denotes the set of its ports.
For each port $v\in P_C$, let $a_v$ be the \emph{anchor} of $v$, i.e., the unique neighbor of $v$ in $V_0$.
Let $m_C=|V(C)|$.
\begin{itemize}
\item If $P_C=\emptyset$, Maker recursively constructs $C$.

\item If $P_C=\{v\}$,
Maker chooses $x\in X_v$ such that $\{\wh{a_v},x\}$ is unclaimed,
claims this edge, sets $\wh v:=x$, and recursively builds $C$
rooted at $v$.

\item Finally, suppose $|P_C|\ge2$, and let
$\zeta_C=\zeta(C,\unset)$. For each $v\in P_C$, Maker constructs a
reservoir $R_v\subseteq X_v$ of size
$2A^{m_C}t^{\zeta_C+1}$ by repeatedly choosing a node
$y\in X_v$ outside all previously constructed reservoirs of this call for which $\{\wh{a_v},y\}$ is unclaimed, claiming this edge, and
adding $y$ to $R_v$. Maker then recursively builds $C$, using
$R_v$ as the candidate set for each $v\in P_C$.
\end{itemize}

\textbf{Analysis.}
We track the dependence on $A$ explicitly by proving that a recursive call on an $m$-node graph uses $O_k(A^{m-1}t^\zeta)$ moves, where the hidden constant is independent of $A$.
Let $m_0=|V_0|$ and $\zeta_0=\zeta(F[V_0],r)$. Since $m_0<m$ and
$\zeta_0\leq\zeta$, the induction hypothesis applies to $F[V_0]$ and
constructs it in $O_k(A^{m_0-1}t^{\zeta_0})$ moves.

We now prove that each component of $F[V_1]$ is processed as specified by the
strategy using $O_k(A^{m-1}t^\zeta)$ moves. Fix a component $C$ and
suppose that all preceding components have already been processed.
Since there are at most $k$ such components, Maker has so far made
$O_k(A^{m-1}t^\zeta)$ moves in the current recursive call. Hence,
Breaker has claimed $O_k(A^{m-1}t^{\zeta+1})$ edges.
By \Cref{clm:pruning}, applied from the start of the current call, when each candidate set $X_v$ for $v\in V(C)$
is pruned, $\Omega_k(A^m t^{\zeta+1})$ nodes of Breaker
degree $O_k(t)$ are left. Removing the at most $k$ already used nodes does not change this bound. Since $m_C<m$, these sets are large enough
for all the recursive calls below when $A$ is sufficiently large.

We consider three cases based on $|P_C|$.
First, suppose $P_C=\emptyset$, and let $\zeta_C=\zeta(C,\unset)$. By the definition of fusibility, $\zeta_C\leq\zeta$, so the pruned candidate sets have at
least $A^{m_C}t^{\zeta_C+1}$ nodes. The induction hypothesis applies to
$C$, which Maker constructs in $O_k(A^{m_C-1}t^{\zeta_C})$ moves.

Now suppose $P_C=\{v\}$. At most $O_k(A^{m-1}t^{\zeta+1})$ nodes $x\in X_v$
have the edge $\{\wh{a_v},x\}$ already claimed. Thus, for sufficiently
large $A$, the pruned set $X_v$ contains a node $x$ satisfying the
requirement in the strategy. Its Breaker degree is $O_k(t)$ when chosen
and remains $O_k(t)$ after Breaker's response. Moreover, $r_C=v$ and
$\zeta_C:=\zeta(C,v)\leq\zeta$, so the induction hypothesis applies to
$C$ rooted at $v$ and uses $O_k(A^{m_C-1}t^{\zeta_C})$ additional moves.

Finally, suppose $|P_C|\geq2$. By the definition of fusibility,
$\zeta_C+1\leq\zeta$. When Maker constructs $R_v$, at most
$O_k(A^{m-1}t^{\zeta+1})$ nodes of $X_v$ have their edge to
$\wh{a_v}$ already claimed, and at most
$2kA^{m_C}t^{\zeta_C+1}$ nodes are in previously completed
reservoirs of this call. Since $m_C<m$, sufficiently large $A$ guarantees enough
choices to construct every $R_v$. Constructing all the reservoirs uses
$O_k(A^{m_C}t^{\zeta_C+1})$ moves.
Before the recursive call on $C$, Maker prunes the candidate sets as
specified by the strategy. By \Cref{clm:pruning}, applied from the start of construction of reservoirs of $C$, she retains at least
$A^{m_C}t^{\zeta_C+1}$ nodes of Breaker degree $O_k(t)$ in each $R_v$,
for $v\in P_C$, and sufficiently many such nodes in each $X_w$, for
$w\in V(C)\setminus P_C$. Thus, the induction hypothesis applies
to $C$. By construction of the reservoirs, Maker also owns the required
edge $\{\wh v,\wh{a_v}\}$ for all $v\in P_C$.

In each case, processing $C$ uses $O_k(A^{m-1}t^\zeta)$ moves. Therefore,
the same bound holds before the next component is processed and, since
there are at most $k$ components, for the entire recursive call. The
induction hypothesis and the case $P_C=\{v\}$ also ensure that every
newly fixed image has Breaker degree $O_k(t)$. Choosing $A$ sufficiently
large in terms
of $k$ completes the induction. Since $m\leq k$,
$A^{m-1}$ is absorbed into the $O_k(\cdot)$ notation.
\end{proof}

We now finish proving \Cref{thm:MB-fusibility-ub}.
Apply \Cref{lem:recursive-strat} to $F = H$ with root $r = \unset$ and $X_v = V(K_n)$ for all $v \in V(H)$. Set $C_k \geq A^k$ so that the candidate sets $X_v$ are sufficiently large. All nodes in each $X_v$ are unused with Breaker degree zero. Thus, Maker builds a copy of $H$ in $O_k(t^{\zeta(H)})$ moves.
\end{proof}

\section{Lower bounds for fast biased Maker--Breaker games}\label{sec:mb-lb}
In this section, we prove lower bounds on the number of moves required for Maker to build a copy of $H$ in a biased game on the complete graph $K_n$, which translate
into query complexity lower bounds for online-erasure-resilient testers with one-sided error, as shown in \Cref{sec:1sided-lb}.
In the following subsections, we prove tight lower bounds for cycles, the 4-clique,
and bicliques, and give a general lower bound for arbitrary graphs based on their maximum 2-density.

Any lower bound for subgraphs extends directly to any graph that contains them, as stated in the following observation.

\begin{observation}
Let $H$ be a graph
and
$H'$ be a subgraph of $H$.
In every
Maker--Breaker game,
building a copy of $H$ requires at least as many Maker moves as building a copy of $H'$.
\end{observation}

\textbf{Notation.}
Consider a biased $(1:t)$ Maker--Breaker game played on $K_n$. Let $q$ denote the number of moves made by Maker.
For all $i\in[q]$,
let $\makergraph{i}$ be the subgraph of $K_n$ on
$V(K_n)$, consisting of edges claimed by Maker \textit{right before} Maker's $i$-th move.
For all $v \in V(\makergraph{i})$, let $\neigh{i}(v)$ denote the neighborhood of node $v$ in $\makergraph{i}$, and let $\degr{i}(v)$ denote its degree.

\subsection{Lower bound for building cycles}\label{sec:mb-lb-cycle}

\begin{theorem}
\label{thm:mb-cycle-lb}
Let $n, t \in \mathbb{N}$.
In the $(1:t)$~Maker--Breaker game played on $K_n$, Maker must make $\Omega(t)$ moves to build a cycle.
\end{theorem}
\begin{proof}
Suppose Maker makes $q \leq \frac{t}{4}$ moves.

\textbf{Breaker strategy.}
Each time Maker claims an edge $e$, Breaker erases up to $t$
unplayed
edges of the form $\{u, w \}$, where $u$ is incident to $e$ and $w$ is incident to an edge previously claimed by Maker.

This Breaker strategy
prevents Maker from
building a cycle.
To see this, note that, for all $j \in [q]$, after the $j$-th move $e$ by Maker, there are at most $4(j-1)$
edges $\{u, w\}$, where $u$ is incident to $e$ and $w$ is incident to a previously claimed edge. Since $t \geq 4q \geq 4(j-1)$, Breaker can erase all such edges, preventing Maker from connecting two nodes that already had claimed edges incident to them, thus preventing any cycles from being built.

Thus, every Maker strategy that builds a cycle must make more than $\frac{t}{4} = \Omega(t)$ moves.
\end{proof}

\subsection{Lower bound for building a 4-clique}\label{sec:mb-lb-4clique}

\begin{theorem}\label{thm:mb-4clique-lb}
Let $n, t \in \mathbb{N}$.
In the $(1 : t)$ Maker--Breaker game played on $K_n$, Maker must make $\Omega(t^2)$ moves to build a $4$-clique.
\end{theorem}

\begin{proof}
Suppose the number of moves made by Maker is $q \leq \frac{t^2}{72}$. Assume w.l.o.g.\ that $t$ is divisible by 3 (the general case can be handled by taking floors, which
does not affect the asymptotic bound).

\begin{figure}[t]
\centering
\begin{tikzpicture}[scale=1, every node/.style={font=\large}, line cap=round]
    \tikzset{
        dot/.style={circle, fill=black, inner sep=1.8pt},
        blueedge/.style={blue, thick},
        blackedge/.style={black, thick},
        rederase/.style={red!75!black, thick}
    }

    \node[dot] (u) at (0,0) {};
    \node at (0.12,-0.32) {$u$};

    \node[dot] (v) at (5.4,0.08) {};
    \node at (5.4,-0.26) {$v$};

    \draw[blueedge, dotted] (u) -- (v);

    \node[dot] (ur1) at (-2.7,1.35) {};
    \node[dot] (ur2) at (-1.9,1.35) {};
    \node[dot] (ur3) at (-1.1,1.35) {};

    \node[dot] (ub1) at (-0.1,1.35) {};
    \node[dot] (ub2) at (0.7,1.35) {};
    \node[dot] (ub3) at (1.5,1.35) {};
    \node[dot] (ub4) at (2.3,1.35) {};

    \draw[blackedge] (u) -- (ur1);
    \draw[blackedge] (u) -- (ur2);
    \draw[blackedge] (u) -- (ur3);

    \draw[blueedge] (u) -- (ub1);
    \draw[blueedge] (u) -- (ub2);
    \draw[blueedge] (u) -- (ub3);
    \draw[blueedge] (u) -- (ub4);

    \node[dot] (vr1) at (4.7,1.35) {};
    \node[dot] (vr2) at (5.5,1.35) {};
    \node[dot] (vb1) at (6.5,1.35) {};
    \node[dot] (vb2) at (7.3,1.35) {};

    \draw[blackedge] (v) -- (vr1);
    \draw[blackedge] (v) -- (vr2);
    \draw[blueedge] (v) -- (vb1);
    \draw[blueedge] (v) -- (vb2);

    \node[dot] (w1) at (-1.7,-0.95) {};
    \node at (-1.7,-1.28) {$w_1$};

    \node[dot] (w2) at (-0.55,-0.95) {};
    \node at (-0.55,-1.28) {$w_2$};

    \node at (0.85,-0.97) {$\cdots$};

    \node[dot] (wm) at (3.15,-0.95) {};
    \node at (3.15,-1.28) {$w_m$};

    \draw[rederase, dashed] (u) -- (w1);
    \draw[rederase, dashed] (u) -- (w2);
    \draw[rederase, dashed] (u) -- (wm);

    \draw[blackedge] (-0.72,0.25)
        arc[start angle=165,end angle=128,radius=0.78];
    \draw[blueedge] (-0.38,0.05)
        arc[start angle=165,end angle=40,radius=0.54];

    \node[black] at (-1.25,0.25) {$d_r(u)$};
    \node[blue]  at (1.05,0.2) {$d_i(u)$};

    \draw[blackedge] (5.05,0.35)
        arc[start angle=155,end angle=80,radius=0.44];
    \draw[blueedge] (5.17,0.2)
        arc[start angle=145,end angle=30,radius=0.31];

    \node[black] at (4.6,0.5) {$d_r(v)$};
    \node[blue]  at (6.25,0.25) {$d_i(v)$};

\end{tikzpicture}
\caption{An illustration of the proof of
\Cref{claim:mb-4clique-degree-product}. Solid black edges are present before Maker's $r$-th move; solid blue edges are additional edges claimed before Maker's $i$-th move; dashed red edges are erased by Breaker while the degree of $v$ is large.}
\label{fig:mb-k4-lb-illustration}
\end{figure}
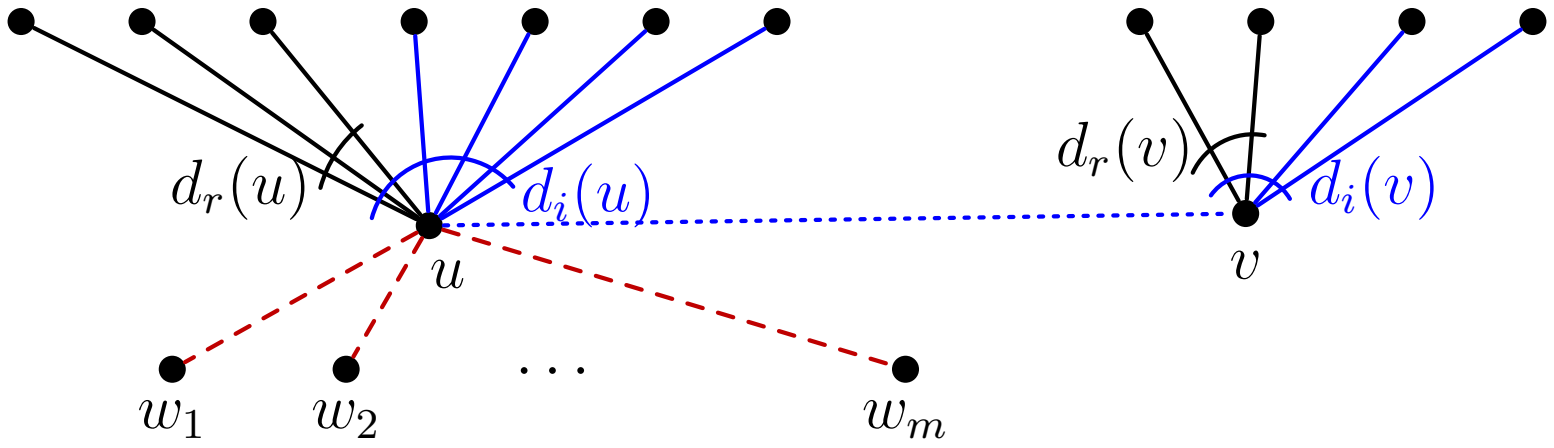

\textbf{Breaker strategy.} For all $i \in [q]$, after Maker claims edge $\{u, v\}$ on her $i$-th move, erase
\begin{enumerate}[label=(\alph*)]

\item
\label{itm:4-clique-breaker-a}
$\frac{t}{3}$ unplayed edges $\{u, w\}$ for $w \in V(K_n)$ with largest degree $\degr{i}(w)$;

\item
\label{itm:4-clique-breaker-b}
$\frac{t}{3}$ unplayed edges $\{v, w\}$ for $w \in V(K_n)$ with largest degree $\degr{i}(w)$;

\item
\label{itm:4-clique-breaker-c}
$\frac{t}{3}$ unplayed diagonals in newly created $4$-cycles, that is, if $\{u, x\}, \{x, y\}, \{v, y\}
\in E(\makergraph{i})$ for some $x, y \in V(K_n)$, erase one of $\{u, y\}$ or $\{v, x\}$.
\end{enumerate}

We will show that, with this strategy, Breaker can erase at least one diagonal for each 4-cycle built by Maker.
\begin{claim}\label{claim:mb-4clique-degree-product}
Fix $i \in [q]$ and let $\{u, v\}$ be the edge claimed by Maker on her $i$-th move. With the specified Breaker strategy,
$\degr{i}(u) \cdot \degr{i}(v) \leq \frac{t}{3}$.
\end{claim}
\begin{proof}
Suppose $d_i(u)d_i(v)>0$ (otherwise, the claim is immediate). Assume w.l.o.g.\ that $u$ reaches degree $\left\lceil\frac{\degr{i}(u)}{2}\right\rceil$ after $v$ reaches degree $\left\lceil\frac{\degr{i}(v)}{2}\right\rceil$ in Maker's graph.
Let $r\in[i-1]$ be the first move on which $\degr{r+1}(u)=\left\lceil\frac{\degr{i}(u)}{2}\right\rceil$---that is, right after Maker's $r$-th move, the degree of $u$ in Maker's graph reaches $\left\lceil\frac{\degr{i}(u)}{2}\right\rceil$.  By definition, $d_r (u)=\left\lceil\frac{\degr{i}(u)}{2}\right\rceil-1.$ Since Maker claims a single edge per move, $i-r\geq d_i(u)-d_r(u)\geq \left\lceil\frac{\degr{i}(u)}{2}\right\rceil.$ Every time the degree of $u$ in Maker's graph increases, Breaker makes $\frac t 3$ erasures of type \ref{itm:4-clique-breaker-a}. Since the degree of $v$ in graphs $G^{(r)},...,G^{(i)}$ is at least  $\left\lceil\frac{\degr{i}(v)}{2}\right\rceil$,
Breaker makes at least $m := \left\lceil\frac{\degr{i}(u)}{2} \right\rceil\cdot \frac{t}{3}$ erasures $\{u, w_1\}, \ldots, \{u, w_m\}$ of type \ref{itm:4-clique-breaker-a} while the degree of $v$ is at least $\left\lceil\frac{\degr{i}(v)}{2}\right\rceil$. (See \Cref{fig:mb-k4-lb-illustration}.)

Since $\{u, v\}$ is not
one of the $m$ erased edges, the degree of each node $w_j$,
for $j \in [m]$,
satisfies $\degr{i}(w_j) \geq \frac{\degr{i}(v)}{2}$.
Let $S = \sum_{j \in [m]} \degr{i}(w_j)$. Then
\begin{align}\label{eq:K4-lb1}
S \geq m \cdot \frac{\degr{i}(v)}{2} \geq \frac{\degr{i}(u)}{2} \cdot \frac{\degr{i}(v)}{2} \cdot \frac{t}{3}.
\end{align}
The number of edges in $\makergraph{i}$ is at most $q$, the total number of moves made by Maker. Since $q \leq \frac{t^2}{72}$, we get $S \leq 2q \leq \frac{t^2}{36}$. Combining this with \eqref{eq:K4-lb1}, we get
$\frac{\degr{i}(u)}{2} \cdot \frac{\degr{i}(v)}{2} \cdot \frac{t}{3} \leq \frac{t^2}{36}$, implying $\degr{i}(u) \cdot \degr{i}(v) \leq \frac{t}{3}$.
\end{proof}

The number of 4-cycles containing the edge $\{u, v\}$ is at most $\degr{i}(u) \cdot \degr{i}(v)$. Since $\degr{i}(u) \cdot \degr{i}(v) \leq \frac{t}{3}$,
Breaker can spoil all of  the newly created 4-cycles by erasing one of the diagonals in each of them, preventing Maker from turning any of them into a 4-clique.
Thus, Maker needs  more than $\frac{t^2}{72}$ moves to build a 4-clique, completing the proof of \Cref{thm:mb-4clique-lb}.
\end{proof}

\subsection{Lower bound for building bicliques}\label{sec:mb-lb-biclique}

\begin{theorem}\label{thm:mb-K_2_k-lb}
Let $k,n, t \in \mathbb{N}$ with $k\geq 2$. For the $(1:t)$ Maker--Breaker game played on $K_n$, Maker needs $\Omega(kt)$ moves to build $K_{2,k}$.
\end{theorem}
\begin{proof}
Assume w.l.o.g.\ that $t$ is even.
Consider the following Breaker strategy:
For all $i \in [q]$, after Maker claims an edge $e$ on her $i$-th move,
for each node $u$ incident to $e$,
erase $\frac{t}{2}$ unplayed edges $\{u, w\}$ for $w$ with largest degree $\degr{i}(w)$.
We show that a Maker that builds a copy of $K_{2,k}$ when playing against this
Breaker strategy needs $q \geq \frac{t}{4}\left\lfloor\frac{k}{2}\right\rfloor=\Omega(kt)$ moves.

Let $\{u, v\}$ and $\{w_1, \ldots, w_{k}\}$ be the two parts of the partition of $K_{2,k}$ built by Maker, where $w_1, \ldots, w_{k}$ are listed in the order they became adjacent to $\{u, v\}$ (i.e., the first of the two edges $\{u, w_i\}$ or $\{v, w_i\}$ is created).
Let $i^*$ be the move on which
Maker claims the first of $\{u, w_{k}\}$ and $\{v, w_{k}\}$.
Assume,
w.l.o.g., the edge claimed by Maker at time $i^*$ is $\{u, w_{k}\}$.

We consider two cases based on the degree $\degr{i^*}(v)$ of node $v$ right before Maker move $i^*$.

\begin{figure}[t]
\centering

\colorlet{erasedcol}{red!75!black}

\resizebox{\linewidth}{!}{\begin{tikzpicture}[
    x=0.9cm,y=0.9cm,
    vertex/.style={
        circle,draw=black,fill=black,
        inner sep=0pt,minimum size=2.3mm
    },
    bluevertex/.style={
        circle,draw=black,fill=blue!60,
        inner sep=0pt,minimum size=2.3mm
    },
    graphedge/.style={black,thick},
    blueedge/.style={blue!75!black,dotted,thick},
    rederase/.style={erasedcol,thick}
]

\node[bluevertex] (w1) at (0.0,3.2) {};
\node[vertex]     (w2) at (1.4,3.2) {};
\node[vertex]     (w3) at (2.8,3.2) {};
\node[bluevertex] (w4) at (4.4,3.2) {};
\node[vertex]     (wp) at (6.2,3.2) {};
\node[vertex]     (wj) at (7.8,3.2) {};
\node[bluevertex] (wk) at (10.2,3.2) {};

\node[vertex] (u) at (4.8,0.0) {};
\node[vertex] (v) at (7.6,0.0) {};

\node[font=\Large,anchor=south] at (w1) {$w_1$};
\node[font=\Large,anchor=south] at (w2) {$w_2$};
\node[font=\Large,anchor=south] at (w3) {$w_3$};

\node[font=\Large,anchor=north west] at (wp) {$w'$};

\node[font=\Large] at (9.0,3.25) {$\cdots$};

\node[font=\Large,anchor=south] at (wk) {$w_k$};

\node[font=\Large,anchor=north east] at (u) {$u$};
\node[font=\Large,anchor=north west] at (v) {$v$};

\draw[graphedge] (w1)--(u);
\draw[graphedge] (w2)--(v);
\draw[graphedge] (w3)--(u);

\draw[graphedge] (w4)--(u);
\draw[graphedge] (w4)--(v);

\draw[graphedge] (wp)--(u);
\draw[graphedge] (wj)--(v);
\draw[graphedge] (wk)--(u);

\draw[blueedge] (u)--(v);

\fill[erasedcol!7]
    (14.7,3.2) ellipse [x radius=3.0cm, y radius=0.62cm];

\draw[erasedcol!45]
    (14.7,3.2) ellipse [x radius=3.0cm, y radius=0.62cm];

\node[vertex] (a1) at (12.6,3.2) {};
\node[vertex] (a2) at (14.0,3.2) {};
\node[vertex] (a3) at (16.8,3.2) {};

\node[font=\Large] at (15.4,3.2) {$\cdots$};

\node[font=\Large,text=erasedcol,anchor=south]
    at (16.5,2.0) {$X$};

\draw[rederase,dashed] (v)--(a1);
\draw[rederase,dashed] (v)--(a2);
\draw[rederase,dashed] (v)--(a3);

\end{tikzpicture}}

\caption{An illustration of Case 2 in the proof of \Cref{thm:mb-K_2_k-lb}. The nodes in $W$ are blue, and the dashed red edges are erased by Breaker while Maker is claiming edges from $v$ to $W$.}
\label{fig:mb-biclique-Case2-lb-illustration}
\end{figure}
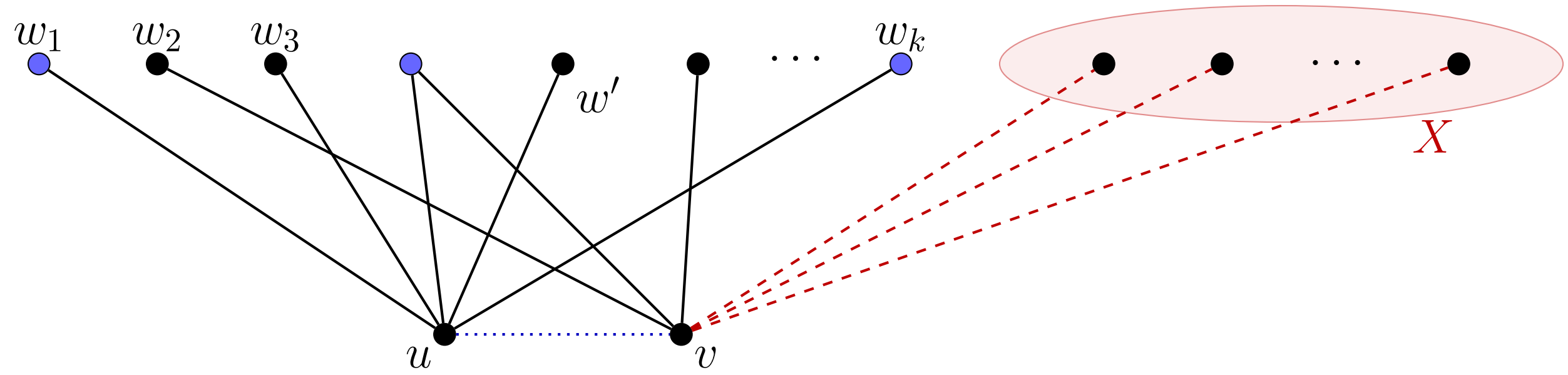

\emph{Case 1: $\degr{i^*}(v) \geq \left\lfloor\frac{k}{2}\right\rfloor$.}
Since the edge $\{v, w_{k}\}$ is never erased, immediately after move $i^*$ by Maker, Breaker erases distinct edges $\{w_{k}, x_1\}, \ldots, \{w_{k}, x_{t/2}\}$ for $x_1, \ldots, x_{t/2} \in V(K_n)$, where $\degr{i^*}(x_j) \geq \left\lfloor\frac{k}{2}\right\rfloor$ for $j \in [t/2]$.
Since the number of edges in the graph is at least half of the sum of the degrees of these nodes, we get
\[
q \geq |E(\makergraph{i^*})| \geq \frac{1}{2} \sum_{j \in [t/2]} \degr{i^*}(x_j) \geq \frac{t}{4}\left\lfloor\frac{k}{2}\right\rfloor.
\]

\emph{Case 2: $\degr{i^*}(v) < \left\lfloor\frac{k}{2}\right\rfloor$.}
Let $w' \in \{w_1, \ldots, w_{k}\}$ be the node such that $\{v, w'\}$ is the last edge from $v$ to $\{w_1, \ldots, w_{k}\}$ claimed by Maker. Let $W$ be
the set of all nodes $w$ in $\{w_1,\ldots,w_{k}\}\setminus\{w'\}$
such that
the edge $\{v, w\}$ is not in Maker's graph $\makergraph{i^*}$. Since $\degr{i^*}(v) < \left\lfloor\frac{k}{2}\right\rfloor$, we have $|W| \geq \left\lfloor\frac{k}{2}\right\rfloor$.

Each time Maker claims an edge $\{v, w\}$ where $w \in W$, Breaker erases $\frac{t}{2}$ distinct unplayed edges adjacent to $v$. Let $X$ be the set of the endpoints of these edges, excluding $v$. (See \Cref{fig:mb-biclique-Case2-lb-illustration}.) Since all erased edges are distinct, $|X|=\frac{t|W|}{2}\geq \frac{t}{2}\left\lfloor\frac{k}{2}\right\rfloor.$
After move $i^*$, all nodes in $\{w_1,\dots,w_{k}\}$, including $w'$, have degree at least 1 in Maker's graph.
For every $w\in W$, when Maker claims $\{v,w\}$, the edge $\{v,w'\}$ is still unplayed, since Maker claims $\{v,w'\}$ last among the edges from $v$ to $\{w_1,\ldots,w_{k}\}$.
Thus, by Breaker's strategy,
since Breaker spared the edge $\{v,w'\}$ and erased edges $\{v,x\}$ for $x\in X$ instead,
each node $x\in X$
has degree at least $1$ at the time $\{v,x\}$ is erased, and hence
$\degr{q}(x)\ge 1$.
By the same reasoning as in Case 1, we have
\[
q \geq |E(\makergraph{q})| \geq \frac{1}{2} \sum_{x\in X}  \degr{q}(x) \geq \frac{t}{4}\left\lfloor\frac{k}{2}\right\rfloor,
\]
showing that $q = \Omega(kt)$, as desired.
\end{proof}

\subsection{Lower bound for all graphs in terms of maximum 2-density}\label{sec:mb-lb-m2}

In this section, we give a Maker--Breaker lower bound for building a general graph $H$ in terms of the maximum 2-density of $H$.

\begin{definition}[Maximum 2-density]\label{def:m2}
For a graph $H$ with at least three non-isolated vertices, its
\emph{maximum $2$-density} is
\[m_2(H) := \max \left\{ \frac{e(F) - 1}{v(F) - 2} : F \text{ is a subgraph of $H$ and } v(F) \geq 3 \right\},\]
where $v(F)$ and $e(F)$ denote the number of vertices and edges of $F$,
respectively.
\end{definition}

In our lower bound, stated next, $\Omega_H(\cdot)$ denotes asymptotic notation in which the hidden constant may depend on the fixed graph $H$.

\begin{theorem}\label{thm:mb-general-lb}
Let $H$ be a graph with at least three non-isolated vertices, and let
$n,t\in\mathbb N$. For the $(1:t)$ Maker--Breaker game played on $K_n$,
Maker needs
$
    \Omega_H\left(t^{m_2(H)-1}\right)
$
moves to build a copy of $H$.
\end{theorem}

\begin{proof}
Bednarska and {\L}uczak~\cite{BednarskaL00} showed that the threshold bias for the Maker--Breaker $H$-game on $K_n$ is $\Theta_H(n^{1/m_2(H)})$. Thus, there is a constant $C_H>0$ such that Breaker wins the $(1:t)$ game of building $H$ on $K_n$ whenever $t\ge C_H \cdot n^{1/m_2(H)}$.
Let $n_0=\left\lfloor (t/C_H)^{m_2(H)}\right\rfloor$, so $n_0=\Theta_H(t^{m_2(H)})$ and Breaker wins the $(1:t)$ $H$-game on $K_{n_0}$.

Consider the game on $K_n$.
If $n<n_0$, Breaker wins by the choice of $n_0$. Next, assume that $n\ge n_0$ and Maker makes $q < \frac{n_0}{2(t+1)}$
moves. We
show that Breaker has a winning strategy.

We adapt to the $(1:t)$ game the argument of Feldheim and Krivelevich~\cite{FeldheimK08} for unbiased games that relates the number of moves to the size of the board required for winning.
Breaker simulates a winning strategy for the $H$-game on $K_{n_0}$, maintaining a partial bijection between vertices incident to claimed edges in the actual game and vertices in the simulated game. Whenever a move introduces a new vertex, Breaker extends the bijection arbitrarily to an unused vertex and responds according to the simulated strategy. After $q < \frac{n_0}{2(t+1)}$  Maker moves, fewer than $n_0$ vertices are incident to claimed edges, so such extensions are always possible. Hence, the simulated winning strategy prevents Maker from building a copy of $H$.

Thus, Maker needs at least $n_0/(2(t+1))=\Omega_H(t^{m_2(H)-1})$ moves to build a copy of $H$.
\end{proof}

\section{Online-erasure-resilient $H$-freeness testing with one-sided error}
\label{sec:fusibility-freeness}

In this section, we consider subgraph-freeness testing with one-sided error in the presence of online erasures. In \Cref{sec:1-sided-tester}, we give a tester based on the Maker strategy from \Cref{sec:fusibility-MB}. In \Cref{sec:1sided-lb}, we give lower bounds on the query complexity for testers with one-sided error, extending from Maker--Breaker lower bounds proved in \Cref{sec:mb-lb}.

\begin{theorem}
\label{thm:fusible-freeness-testing}
Let $H$ be a $k$-node graph with fusibility $\zeta(H)$.
Let $\eps \in (0, 1)$,
$n \in \mathbb{N}$, and let $\del = \del(\eps, H) \in (0, 1)$ be as in the Graph Removal Lemma (\Cref{lem:graph-removal-lemma}).
There is a constant $c_k \in (0, 1)$
such that if $t \in \mathbb{Z}^+$ satisfies $t \leq c_k \delta\, n^{1/(\zeta(H)+1)}$,
there is a nonadaptive $t$-online-erasure-resilient $\eps$-tester for $H$-freeness with one-sided error and query complexity $O_k(t^{\zeta(H)} / \delta^{\zeta(H)+1})$.
\end{theorem}

Our strategy to prove \Cref{thm:fusible-freeness-testing} is as follows: In \Cref{sec:lift}, we describe how to lift a nonadaptive, oblivious Maker strategy for building $H$ on $K_n$ to create an online-erasure-resilient tester for $H$-freeness. In \Cref{sec:1-sided-tester}, we give such a strategy, which translates into a tester and consequently shows \Cref{thm:fusible-freeness-testing}.

We start with our formalization of a nonadaptive oblivious Maker strategy.
\begin{definition}[Oblivious Maker strategy]
\label{def:oblivious-maker-strategy}
A randomized $q$-query strategy $M$ is an
\emph{oblivious Maker strategy for $H$}
if it makes queries of the form $\{u, v\} \in \binom{V(K_n)}{2}$ through an online-erasure oracle that makes up to $t$ erasures after each query of $M$, such that:
\begin{enumerate}
    \item
    All queries of strategy $M$ are determined based solely on its random coins, independently of all query answers.
    \item Its random coins produce an injection $\phi \colon V(H) \to [n]$, such that, for every $\{u, v\} \in E(H)$, strategy $M$ queries the pair $\{\phi(u), \phi(v)\}$ exactly once.
\end{enumerate}
Strategy $M$ returns the injection $\phi \colon V(H) \to [n]$ after making its queries.
Let $\beta(M)$ denote the maximum probability that $M$ fails to claim some pair $\{\phi(u), \phi(v)\}$ for $\{u,v\}\in E(H)$ against a $t$-online-erasure oracle (with no erasures when $M$ begins, as per \Cref{def:online-tester}), where the maximum is taken over all adversary strategies.
\end{definition}

\subsection{Black-box lifting oblivious Maker strategy to tester}
\label{sec:lift}

In this section, we state and prove \Cref{lem:lift}, which allows us
to convert an oblivious Maker strategy for $H$ into an online-erasure-resilient tester for $H$-freeness.

\begin{lemma}[Lifting lemma]
\label{lem:lift}
For all $k$-node graphs $H$ there exists a constant $C_k>0$ such that for all $\eps \in (0, 1)$, there exists $\del := \del(\eps, H)$ such that the following holds: For all $t,n,q \in \N$, if $n \geq C_k \sqrt{qt}/\del$, and $M$ is an oblivious Maker strategy for $H$ that makes $q$ queries and has $\beta(M) \leq \del/4$, then there is a $t$-online-erasure-resilient $\eps$-tester for $H$-freeness with one-sided error that makes $O(q/\delta)$ queries.
\end{lemma}
\begin{proof}
Let $M$ be an oblivious Maker strategy for $H$ as described in the statement. We define a tester $\cA$ for $H$-freeness that uses $M$ in a black-box manner in \Cref{alg:lift}.

\begin{algorithm}[h]
    \caption{Online-erasure-resilient tester $\cA$ using oblivious Maker strategy $M$ for $H$}
    \label{alg:lift}
    \begin{algorithmic}
    \label{alg:lift-algorithmic}
        \State \textbf{Input:} Oblivious Maker strategy $M$ for $H$, query access to an $n$-node graph $G$ through adversarial oracle $\cO$.
        \begin{algorithmic}[1]
        \State $\textsc{found} \gets \textsc{false}$.
        \Loop{ $s = \ceil{4/\del}$ times}
            \State Sample a uniformly random permutation $\pi \colon [n] \to [n]$.
            \State Simulate $M$ with fresh randomness, and let $e_1, \ldots, e_q$ denote its queries to $K_n$.
            \State For each $i \in [q]$, query $\cO(\pi(e_i))$ and record the answer.
            \State Let $\phi \colon V(H) \to [n]$ be the injection output by $M$.
            \State If all queries $\cO(\{\pi(\phi(u)), \pi(\phi(v))\})$ returned $1$, set $\textsc{found} = \textsc{true}$.

        \EndLoop
        \State If $\textsc{found} = \textsc{false}$, \textbf{accept}. Otherwise, \textbf{reject}.
        \end{algorithmic}
    \end{algorithmic}
\end{algorithm}

Clearly, $\cA$ makes $qs$ queries, and is nonadaptive: since the queries of $M$ do not depend on previous answers, neither do the queries of $\cA$. Note that the Boolean $\textsc{found}$ exists to ensure that the tester $\cA$ does not stop before executing all queries, thus ensuring nonadaptivity.

We now show that, under the conditions in the lemma, $\cA$ is a $t$-online-erasure-resilient $\eps$-tester for $H$-freeness. Let $G$ be an $n$-node graph.

First, assume that $G$ is $H$-free. We argue that, for each iteration of \Cref{alg:lift}, at least one query $\cO(\{\pi(\phi(u)), \pi(\phi(v))\})$ does not return $1$. If all queries returned $1$, then since $M$ returns an injection $\phi \colon V(H) \to [n]$, the resulting image $\pi(\phi(H))$ of $V(H)$ is an embedding of $H$ into $G$. Such an embedding cannot exist, a contradiction.

Now, assume that $G$ is $\eps$-far from being $H$-free. By the Graph Removal Lemma (\Cref{lem:graph-removal-lemma}) there exists a constant $\delta := \del(\eps, H)$ such that a random injection from $V(H)$ to $V(G)$ is an embedding of $H$ into $G$ with probability at least $\delta$. Since $\phi$ is an injection and fixed independently of the uniformly random permutation $\pi$, in each iteration of $\cA$, the map $\pi \circ \phi$ is a uniformly random injection. Hence, $(\pi \circ \phi)(H)$ is an embedding of $H$ into $G$ with probability at least $\delta$ in every round.

Next, we bound the probability that the queries made by $M$ are erased. Note that we can only use the condition $\beta(M) \leq \frac{\del}{4}$ in an iteration of $\cA$ if we can show that, with high probability, $M$ does not query edges that were erased by the adversary in previous rounds.
Since at most $qst$ total erasures are made and each query $\pi(e_i)$ is uniform conditioned on previous iterations, the probability that a specific pair $\{(\pi \circ \phi)(u), (\pi \circ \phi)(v)\}$ for $\{u, v\} \in E(H)$ was erased in a prior iteration is at most $qst/\binom{n}{2}$. Since $|E(H)| \leq k^2$, the probability that at least one of the edges $\{(\pi \circ \phi)(u), (\pi \circ \phi)(v)\}$ for $\{u, v\} \in E(H)$ was erased in a previous iteration is at most $k^2 q st/\binom{n}{2}$, which is at most $\del/4$ by our requirement that $n \geq \Omega(k\sqrt{qst/\delta})$.

Thus, the probability that some pair $\{(\pi \circ \phi)(u), (\pi \circ \phi)(v)\}$ for $\{u, v\} \in E(H)$ is erased before being queried during an iteration of $\cA$ is at most $\beta(M) + \frac{\delta}{4}\leq \frac{\del}{4} + \frac{\del}{4} \leq \frac{\del}{2}$, since, for fixed $\pi$, relabeling by $\pi^{-1}$ turns the adversary's erasures during this iteration into an adversary against $M$ as in \Cref{def:oblivious-maker-strategy}. Since each $(\pi \circ \phi)(H)$ is an embedding of $H$ in $G$ with probability at least $\delta$, the probability that such an embedding is found with the edges $\{(\pi \circ \phi)(u), (\pi \circ \phi)(v)\}$ for all $\{u, v\} \in E(H)$ being successfully claimed (and thus returning $1$) is at least $\frac{\del}{2}$. Since \Cref{alg:lift} has $s = \ceil{4/\del}$ iterations that use fresh randomness, the bounds above hold conditioned on any history of previous iterations, so the probability that all rounds fail to produce a claimed embedding in $G$ is at most
\[(1 - \del/2)^s \leq \exp(-s\del/2) \leq e^{-2} \leq \frac{1}{3},\]
so $\cA$ successfully rejects with probability at least $\frac{2}{3}$, as desired.
\end{proof}

\subsection{An oblivious Maker strategy for $H$ based on fusibility}
\label{sec:1-sided-tester}

In this section, we adapt our Maker strategy from \Cref{thm:MB-fusibility-ub} into an oblivious one, and complete the proof of \Cref{thm:fusible-freeness-testing}.

\begin{theorem}
\label{theorem:oblivious-procedure}
Let $H$ be a $k$-node graph, and let $M$ be \Cref{alg:freeness-test}. Then $M$
is an oblivious Maker strategy for $H$ that makes $O_k((t/\del)^{\zeta(H)})$ queries, with $\del$ as in \Cref{thm:fusible-freeness-testing}.
Furthermore,
if $t \leq c_k \del n^{1/(\zeta(H)+1)}$, then $\beta(M) \leq \frac{\del}{4}$.
\end{theorem}

Throughout this section and within our algorithms, let $A_k > 0$ be a sufficiently large constant depending only on $k$. Note that the condition $t \leq c_k \del n^{1/(\zeta(H)+1)}$ for small enough $c_k$ gives $n \geq B_k/\del \geq B_k$ for sufficiently large constant $B_k > 0$.

\subsubsection{The strategy}

We now state our oblivious Maker strategy for $H$ in \Cref{alg:freeness-test}.

\begin{algorithm}[h]
    \caption{
    $\FreenessTest(H)$
    }
    \label{alg:freeness-test}
    \begin{algorithmic}
    \label{alg:freeness-test-algorithmic}
        \State \textbf{Input:} Graph $H$ on $k$ nodes.
        \begin{algorithmic}[1]
        \State Let $[n] = U_1 \sqcup \ldots \sqcup U_k$ be a uniformly random partition of $[n]$ with parts of size $\ceil{\frac{n}{k}}$ or $\floor{\frac{n}{k}}$.
        \State Writing $V(H) = \{v_1, \ldots, v_k\}$, define $S \colon V(H) \to 2^{[n]}$ by $S(v_i) = U_{i}$.        \State Run $\FreenessEmbed(H, \unset, \unset, S)$.
        \State \textbf{Return} the map $\phi \colon V(H) \to [n]$ given by $\phi(v) = \hat v$ for each $v \in V(H)$, where each $\hat v$ is assigned by the above call to $\FreenessEmbed$.
        \end{algorithmic}
    \end{algorithmic}
\end{algorithm}
\begin{algorithm}[h!]
    \caption{
    $\FreenessEmbed(F, r, \hat r, S)$
    }
    \label{alg:freeness-embed}
    \begin{algorithmic}
    \label{alg:freeness-embed-algorithmic}
        \State \textbf{Input:} Graph $F$, root $r \in V(F) \cup \{\unset\}$, image $\hat r \in [n] \cup \{\unset\}$, map $S \colon V(F) \to 2^{[n]}$.
        \begin{algorithmic}[1]
        \If{$V(F) = \{v\}$}
            \If{$v \neq r$} sample $\hat v \gets S(v)$ uniformly at random.
            \EndIf
            \label{line:freeness-sample-1}
        \Else
        \State Let $(V_0, V_1)$ be a split of $(F, r)$ attaining $\zeta(F, r)$ as in \Cref{def:fusibility}.
        \State Run $\FreenessEmbed(F[V_0], r, \hat r, S)$.
        \For{each component $C$ of $F[V_1]$}
            \If{$P_C = \emptyset$}
                \State Run $\FreenessEmbed(C, \unset, \unset, S)$.
            \ElsIf{$P_C = \{v\}$}
                \State Sample $\hat v \gets S(v)$ uniformly at random, and query $\{\hat a_v, \hat v\}$.
                \label{line:freeness-query-light}
                \State Run $\FreenessEmbed(C, v, \hat v,  S)$.
            \Else
                \State $\rho_C \gets \ceil{A_k^{2|V(F)|-3} \left(t/\del\right)^{\zeta(C, \unset) + 1}}$.
                \label{line:reservoir-size}
                \For{each $v \in V(C)$}
                    \If{$v \in P_C$}
                        \State Sample $Y_v \subseteq S(v)$ with $|Y_v| = \rho_C$ uniformly at random.
                        \label{line:sample-reservoir}
                        \State Query each $\{\wh{a_v}, y\}$ for $y \in Y_v$ in a uniformly random order.
                        \label{line:freeness-query-heavy}
                    \EndIf
                    \State $S'(v) \gets Y_v$ if $v \in P_C$, and $S'(v) \gets S(v)$ otherwise.
                \EndFor
                \State Run $\FreenessEmbed(C, \unset, \unset, S')$.
                \label{line:recursive-call-component}
            \EndIf
        \EndFor
        \EndIf
        \end{algorithmic}
    \end{algorithmic}
\end{algorithm}

\Cref{alg:freeness-embed} attempts
to embed a uniformly random copy of $H$ into the graph $K_n$. It does this by following an analogue of Maker's strategy from \Cref{sec:fusibility-MB}, but with several differences. It is fully nonadaptive and oblivious, meaning that its queries do not depend on answers to prior queries, and it does not see which erasures the adversary makes.

To ensure that the resulting injection is uniformly distributed and unpredictable, rather than deterministically selecting images $\hat v$ for nodes $v$ as Maker does, \Cref{alg:freeness-embed} samples them uniformly at random from the corresponding candidate set $S(v)$. It also builds reservoirs at random, sampling a uniformly random subset of the desired size from the candidate set.

Maker's strategy in \Cref{sec:fusibility-MB} continuously prunes the candidate sets from which it samples images; a nonadaptive strategy cannot do this, since it does not observe erasures.
To maintain nonadaptivity, the oblivious strategy draws all samples from the non-pruned candidate set $S(v)$, thus incurring a failure mode unseen in the Maker strategy: the oblivious strategy can query an erased edge.

Aside from these differences, \Cref{alg:freeness-embed} iterates through the split and components just like Maker's strategy, building an attempted embedding $\phi \colon V(H) \to [n]$ by designating images $\hat v$ as it goes.
To ensure that candidate sets of different nodes do not overlap (which would violate injectivity and independence), \Cref{alg:freeness-test} partitions $[n]$ into $k$ parts of nearly equal size, and then assigns one to each $S(v)$.

\subsubsection{Analysis of strategy}
The analysis proceeds as follows: \Cref{lem:query-complexity} shows that \Cref{alg:freeness-test} has the desired query complexity. In \Cref{lem:erasures-rare} (whose proof is deferred to \Cref{sec:bounding-erasures}), we show that the probability that a needed edge $\{\phi(u), \phi(v)\}$ is erased by the adversary before the oblivious strategy queries it is small, which we then use to appropriately bound $\beta(M)$. Finally, we conclude with the proofs of \Cref{theorem:oblivious-procedure}, and consequently \Cref{thm:fusible-freeness-testing}.

\begin{lemma}
\label{lem:query-complexity}
A run of $\FreenessEmbed(F, r, \cdots)$ makes at most $\overline T(F,r) := A_k^{2(|V(F)|-1)} (\frac{t}{\del})^{\zeta(F, r)} = O_k((\frac{t}{\del})^{\zeta(F,r)})$ queries.
\end{lemma}
\begin{proof}
Let $Q(F,r)$ denote the number of queries made by a run of $\FreenessEmbed(F,r, \cdots)$.
Inspecting \Cref{alg:freeness-embed}, we have $Q(F, r) = 0$ for $|V(F)| = 1$. For $|V(F)|\geq 2$, we have the recursive formula
\begin{equation}
\label{eqn:query-complexity-recursion}
Q(F, r) = Q(F[V_0], r) \; + \!\!\sum_{C : P_C = \emptyset} \!\!\! Q(C, \unset) \; + \!\!\sum_{C : |P_C| = 1}\!\!\! (1 + Q(C, r_{C})) + \sum_{C : |P_C| \geq 2} \!\!\!\left(\rho_C |P_C| + Q(C, \unset)\right).
\end{equation}
Letting $m = |V(F)|$, we have $\rho_C = \ceil{A_k^{2m-3} (t/\del)^{\zeta(C, \unset) + 1}}$ and $|P_C| \leq k$ for all $C \in \cC(V_1)$.
Furthermore, by \Cref{def:fusibility}, we have
\[
\zeta(F[V_0], r) \leq \zeta(F,r), \quad
\zeta(C, r_{C}) \leq \zeta(F, r) \text{ for $|P_C| = 1$}, \quad
\zeta(C, \unset) + 1 \leq \zeta(F, r) \text{ for $|P_C| \geq 2$}.
\]
Then $\rho_C |P_C| \leq 2k A_k^{2m-3} (t/\del)^{\zeta(C, \unset)+1} \leq 2k A_k^{2m-3} (t/\del)^{\zeta(F,r)}$.
A straightforward induction then shows $Q(F,r) \leq \overline T(F, r)$.
\end{proof}

\begin{lemma}[Erasures are rare]
\label{lem:erasures-rare}
Assume $t \leq c_k \del n^{1/(\zeta(H)+1)}$.
Consider a run of $\FreenessEmbed(H, \unset, \unset, S)$, and fix $\{u, v\} \in E(H)$.
The probability that $\{\phi(u), \phi(v)\}$ is erased during this run before it is queried is at most $\frac{\del}{4k^2}$.

\end{lemma}
We defer the proof of \Cref{lem:erasures-rare} to \Cref{sec:bounding-erasures}. We now prove \Cref{theorem:oblivious-procedure}.
\begin{proof}[Proof of \Cref{theorem:oblivious-procedure}]
First, the query complexity follows from \Cref{lem:query-complexity}. Next, note that $M$ is nonadaptive, since all queries are determined only by the strategy's coins and $M$ does not record or use any answers to queries.

Each $v \in V(H)$ is assigned an image $\phi(v)$ exactly once from distinct parts of $V(G)$ (using the partition in \Cref{alg:freeness-test}), so the resulting map $\phi$ is injective.
Furthermore, for fixed $\{u, v\} \in E(H)$, the pair $\{\phi(u), \phi(v)\}$ is queried exactly once. Indeed, it is queried only in a recursive call
where, w.l.o.g., $u \in V_0$ and $v \in P_C$, with $u = a_v$.
The pair is then queried once during this recursive call, either on Line~\ref{line:freeness-query-light} if $|P_C| = 1$, or on Line~\ref{line:freeness-query-heavy} if $|P_C| \geq 2$.
By \Cref{lem:erasures-rare},
$\beta(M)
\leq \sum_{\{u, v\} \in E(H)} \Pr[\text{$\{\phi(u), \phi(v)\}$ erased before queried}] \leq k^2 \cdot \frac{\del}{4k^2} \leq \frac{\del}{4}.$
\end{proof}

Finally, we prove \Cref{thm:fusible-freeness-testing}.
\begin{proof}[Proof of \Cref{thm:fusible-freeness-testing}]
By \Cref{theorem:oblivious-procedure}, the strategy $M$ in \Cref{alg:freeness-test} is an oblivious Maker strategy for $H$ making $q = O_k((t/\del)^\zeta)$ queries with $\beta(M) \leq \del/4$. It remains to verify the condition $n \geq C_k \frac{\sqrt{qt}}{\del}$ of \Cref{lem:lift}. Indeed, the bound $t \leq c_k \del n^{1/(\zeta(H)+1)}$ implies
$qst/\del = O_k (c_k^{\zeta(H)+1} n/\del)$ where $s = \ceil{4/\del}$. Since $n \geq B_k / \del$ for sufficiently large $B_k$ when $c_k$ is sufficiently small, we get $qst/\del \leq n^2/C_k^2$. So, by \Cref{lem:lift}, there is a nonadaptive $t$-online-erasure-resilient $\eps$-tester for $H$-freeness with one-sided error making $qs = O_k(t^{\zeta(H)}/\del^{\zeta(H)+1})$ queries.
\end{proof}

\subsubsection{Bounding erasure probability}
\label{sec:bounding-erasures}

In this subsection, we give the proof of \Cref{lem:erasures-rare}.
We first prove a claim stating that the adversary cannot erase more than a $\delta$-fraction of the smallest candidate set in any call to $\FreenessEmbed$.
\begin{claim}[Candidate sets mostly stay untouched]
\label{lem:reservoir-safe}
Assume $t \leq c_k \del n^{1/(\zeta(H)+1)}$, and fix a call of $\FreenessEmbed$ on $(F, r)$ with $|V(F)| \geq 2$. Then, with $\overline T(F,r)$ as in \Cref{lem:query-complexity}, we have $\overline T(F, r) \cdot t \leq \frac{\del}{A_k} \min_{v \in V(F) \setminus \{r\}} |S(v)|$.
\end{claim}
\begin{proof}
Throughout, write $P(F,r) := \min_{v \in V(F) \setminus \{r\}} |S(v)|$.
We induct on the nested calls. For the top call on $(H, \unset)$, we have, by the bound on $t$,
\[
\overline{T}(H, \unset) t \leq A_k^{2(k-1)} \frac{t^{\zeta(H)+1}}{\del^{\zeta(H)}} \leq A_k^{2k} c_k \del n \leq \frac{\del n}{2k \cdot A_k} \leq \frac{\del}{A_k} P(H, \unset),
\]
where the last step uses $P(H, \unset) \geq \floor{\frac{n}{k}} \geq \frac{n}{2k}$.
Now, suppose the statement holds for a recursive call $(F,r)$. Consider the recursive call $(F[V_0], r)$. Since
$S$ is unchanged, we have $P(F[V_0], r) \geq P(F, r)$. Furthermore, since $\overline{T}(F[V_0], r) \leq \overline{T}(F, r)$, we obtain
\[
\overline{T}(F[V_0], r) \cdot t \leq \overline{T}(F, r) \cdot t \leq \frac{\del}{A_k} P(F, r) \leq \frac{\del}{A_k} P(F[V_0], r).
\]
If the recursive call is $(C, r_{C})$ with $|P_C| \leq 1$, the argument is identical to that for $(F[V_0], r)$.
If $|P_C| \geq 2$, then $P(C, \unset) = \rho_C$ as on Line~\ref{line:reservoir-size} (which holds since $\rho_C \leq 2 A_k^{2|V(F)|-3} (t/\del)^{\zeta(F,r)} \leq P(F,r)$ by the inductive hypothesis, and $P(C, \unset) \geq \min\{\rho_C, P(F,r)\}$). Using the definition of $\rho_C$, we obtain
\[
\overline{T}(C, \unset) \cdot t \leq A_k^{2(|V(C)| - 1)} \left(\frac{t}{\del} \right)^{\zeta(C, \unset)} \cdot t
\leq \frac{\del}{A_k} \rho_C = \frac{\del}{A_k} P(C, \unset). \qedhere
\]
\end{proof}

Next, we prove a claim which bounds the probability that a node $z \in S(v)$ can become the image of a node $v \in V(H)$. Throughout, let $q$ denote the number of queries made by \Cref{alg:freeness-test}.

\begin{claim}
\label{clm:spread}
Assume that $t \leq c_k \del n^{1/(\zeta(H)+1)}$.
Fix
$i \in \{0, \ldots, q\}$, and let
$v \in V(H)$ be such that $\phi(v)$ is not assigned by query $i$.
Let $S(v)$ be the candidate set of $v$ in the innermost call of $\FreenessEmbed$ that contains $v$.
If a reservoir $Y_v \subseteq S(v)$ has been sampled on Line~\ref{line:sample-reservoir}
and the recursive call on Line~\ref{line:recursive-call-component} has not yet started, let
$W_v \subseteq Y_v$ be the nodes already queried on Line~\ref{line:freeness-query-heavy} ($W_v = Y_v$ once all of $Y_v$ is queried). Otherwise, set $W_v = \emptyset$. Then, for each $z \in S(v)$, conditioning on all history up to and including query $i$,
\[
\Pr[\phi(v) = z] \leq \begin{cases}
    \frac{1}{|Y_v|}, & \text{if $z \in W_v$}; \\
    \frac{1}{|S(v)|}, & \text{otherwise}.
\end{cases}
\]
\end{claim}

\begin{proof}
Condition on all history of the tester and adversary up to and including query $i$.
First, we note that if $W_v = \emptyset$, then for every $z \in S(v)$ we have

\begin{equation}
\label{eqn:spread-evenly}
\Pr[\phi(v) = z] = \frac{1}{|S(v)|}.
\end{equation}
Indeed, consider the innermost call of $\FreenessEmbed$.
If the image $\phi(v)$ is chosen at a call of $\FreenessEmbed$, then it is sampled uniformly from $S(v)$. Otherwise, if instead a reservoir $Y_v$ is built from $S(v)$, then a straightforward induction shows that a node $z \in S(v)$ in the reservoir has probability $\frac{|Y_v|}{|S(v)|} \cdot \frac{1}{|Y_v|} = \frac{1}{|S(v)|}$ of being chosen as the image of $\phi(v)$.

We now show the claim.
First, suppose $z \in W_v$, so $z$ has already been added to the reservoir $Y_v$, and in the next corresponding recursive call to $\FreenessEmbed$, the candidate set becomes $Y_v$,
from which it is eventually sampled uniformly at random. Using \Cref{eqn:spread-evenly} for $Y_v$ in place of $S(v)$ immediately implies this case.

If $z \in S(v) \setminus W_v$, then for $z$ to eventually be chosen as the image $\phi(v)$, it must be added to $Y_v$ in its construction, and then chosen as the image in a later recursive call. Since $|Y_v| - |W_v|$ elements have yet to be added to $Y_v$ and $|S(v)| - |W_v|$ elements can be chosen from, we have
\[
\Pr[\phi(v) = z] \leq \frac{|Y_v| - |W_v|}{|S(v)| - |W_v|} \cdot \frac{1}{|Y_v|} \leq \frac{1}{|S(v)|},
\]
where the last inequality follows from $|S(v)| \geq |Y_v| \geq |W_v|$, completing the proof.
\end{proof}
We now proceed with the proof of \Cref{lem:erasures-rare}.
\begin{proof}[Proof of \Cref{lem:erasures-rare}]

The pair $\{\phi(u), \phi(v)\}$ is queried exactly once in a unique call of $\FreenessEmbed$ where, w.l.o.g., we have $u \in V_0$ and $v \in P_C$ for some $C$, so that $u = a_v$, and the image $\phi(u)$ is chosen before $\phi(v)$.

If $\{\phi(u), \phi(v)\}$ is queried by the strategy at time $i_{uv} \in \{0, \ldots, q\}$, by a union bound, the probability that $\{\phi(u), \phi(v)\}$ is erased before this query is
\begin{equation*}
\Pr[\text{$\{\phi(u), \phi(v)\}$ erased before query $i_{uv}$}] \leq \!\sum_{i = 1}^{q}
\!\Pr[\text{$\{\phi(u), \phi(v)\}$ erased at
$i$ and not yet queried}].
\end{equation*}

Suppose a pair $\{a, b\}$ is erased at query $i$.
There are two cases, which we separately consider. Below, the set $W_v$ is as in \Cref{clm:spread}.

\emph{Case 1:
Neither $a$ nor $b$ is in $W_v$ at query $i$.}
Let $(F, r)$ be the innermost recursive call currently containing $v$, and attribute this erasure to $(F, r)$. We have $v \neq r$, since $\phi(v)$ is not chosen prior to query $i_{uv}$ and $i < i_{uv}$. So, $|S(v)| \geq P(F,r) := \min_{w \in V(F) \setminus \{r\}} |S(w)|$. Since neither $a$ nor $b$ is in $W_v$, we have $\Pr[\phi(v) = z] \leq \frac{1}{|S(v)|}$ for $z \in \{a, b\}$ by \Cref{clm:spread}, and a union bound over $a$ and $b$ gives $\Pr[\{\phi(u), \phi(v)\} = \{a, b\}] \leq \frac{2}{|S(v)|} \leq \frac{2}{P(F,r)}$.
The number of erasures attributed to $(F, r)$ is at most the number made
during this recursive call to $\FreenessEmbed$ on $(F, r)$, which is at most $\overline{T}(F, r) t \leq \frac{\del P(F,r)}{A_k}$ by \Cref{lem:reservoir-safe}, so
\[
\Pr[\text{$\{\phi(u), \phi(v)\}$ erased by erasure attributed to $(F, r)$}] \leq \frac{2}{P(F,r)} \cdot \frac{\del P(F,r)}{A_k} = \frac{2 \del}{A_k}.
\]
Since each erasure is attributed to one of the at most $k$ recursive calls on a subgraph containing $v$, the probability that $\{\phi(u), \phi(v)\}$ is erased during any of them is
$
\Pr[\text{$\{\phi(u), \phi(v)\}$ erased in Case 1}] \leq \frac{2 k \del}{A_k}$.

\emph{Case 2:
At least one of $a$ or $b$ is in $W_v$ at query $i$.}
Let $(F, r)$ be the call that constructs the reservoirs of the component $C$ with $v \in P_C$. Note that $|P_C| \geq 2$ since the reservoir $Y_v$ is being constructed.
Let $z \in \{a, b\}$ be the endpoint that has been already queried during the construction of $Y_v$, so that $z \in Y_v$ and $z \in W_v$. Then, $\{a, b\}$ is $\{\phi(u), \phi(v)\}$ only if $\phi(v) = z$, and $\phi(u)$ is the other endpoint $z'$. We bound the probability of this.

First, if $u = a_v$ in this call, then $\phi(v) = z$ implies that the pair $\{\phi(u), \phi(v)\}$ was already queried before this erasure, contributing no probability. So, suppose $u \neq a_v$ in this call. Note that $u \in V(C)$, i.e., $u$ and $v$ are in the same component $C$. Indeed, since $v \in C$, we have $N_F(v)\subseteq \{a_v\} \cup V(C)$. Since $u \neq a_v$ and $u \in V(F)$ (as otherwise $u$ and $v$ would have been separated in an earlier call), we have $u \in V(C)$.

The images of nodes in $V(C)$ are only sampled in the recursive call for $C$, so neither image of $u$ nor of $v$ has been assigned. Moreover, since $S(u)$ and $S(v)$ lie in disjoint parts of the partition selected in this iteration of \Cref{alg:freeness-test}, $\phi(u)$ and $\phi(v)$ are sampled independently. Since each node in $V(C)$ has a candidate set of size at least $\rho_C$, applying  \Cref{clm:spread} gives
\[
\Pr[\phi(u) = z', \phi(v) = z] = \Pr[\phi(u) = z'] \cdot \Pr[\phi(v) = z] \leq \frac{1}{\rho_C^2}.
\]
Constructing the reservoirs of component $C$ consists of $\rho_C |P_C| \leq k \rho_C$ queries, so at most $k \rho_C t$ erasures occur during the construction. Using the definition of $\rho_C$ on Line~\ref{line:reservoir-size}, we get
\[
\Pr[\text{$\{\phi(u), \phi(v)\}$ erased during reservoir construction of $C$}] \leq k \rho_C t \cdot \frac{1}{\rho_C^2} = \frac{kt}{\rho_C} \leq \frac{k \del}{A_k}.
\]
Since at most $k$ recursive calls contain $v$, the probability that $\{\phi(u), \phi(v)\}$ is erased in any of them is therefore
$\Pr[\text{$\{\phi(u), \phi(v)\}$ is erased in Case 2}] \leq \frac{k^2 \del}{A_k}$, completing Case 2.

Finally, a union bound over the two cases gives that, for sufficiently large $A_k$,
\[
\Pr[\text{$\{\phi(u), \phi(v)\}$ is erased before it is queried}] \leq
\frac{2k\del}{A_k} + \frac{k^2 \del}{A_k} \leq \frac{\del}{4k^2}. \qedhere
\]
\end{proof}

\subsection{Lower bounds for testers with one-sided error}
\label{sec:1sided-lb}

In this section, we show how lower bounds on the moves required by Maker in a $(1:t)$ Maker--Breaker game on $K_n$ directly imply lower bounds for the query complexity of online-erasure-resilient testers with one-sided error. This is formalized by the following observation.

\begin{observation}
\label{obs:mb-tester-queries}
Let $H$ be a graph and $\chi(H)$ be its chromatic number.
Let $t \in \mathbb{N}$, let $n \in \mathbb{N}$ be sufficiently large, and let $q \colon \mathbb N \to \mathbb N$.
Suppose that,
in the $(1:t)$ Maker--Breaker game played on $K_n$, Maker
needs
at least $q(t)$ moves to build a copy of $H$.
Then, for all $\eps \in (0, \frac{1}{2(\chi(H)-1)})$, every $t$-online-erasure-resilient $\eps$-tester for $H$-freeness with one-sided error must make at least $q(t)$ queries.
\end{observation}

\begin{proof}
Let $\ex(n, H)$ denote the maximum number of edges in any $H$-free graph on $n$ nodes.
By the \erdosstone Theorem \cite{ErdosS46}, for sufficiently large $n$,
\[
\ex(n, H)
= \left(1 - \frac{1}{\chi(H) - 1} + o(1)\right) \binom{n}{2}
\leq \left(1 - \frac{1}{2(\chi(H)-1)} \right) \binom{n}{2}.
\]
Since the complete graph $K_n$ has $\binom{n}{2}$ edges, it is $\eps$-far from
being
$H$-free
for all $\eps \in (0, \frac{1}{2 (\chi(H)-1)})$.
Fix
such $\eps$
and
a $t$-online-erasure-resilient $\eps$-tester $\cA$ for $H$-freeness with one-sided error.
Since $\cA$ has one-sided error,
it rejects only if it finds a copy of $H$.
Maker in the $(1:t)$ Maker--Breaker game on $K_n$ can claim the edges queried by $\cA$ on input $K_n$ and thus succeed in building $H$ with probability at least $\frac 23$. Since every Maker strategy for building $H$ requires at least $q(t)$ moves, algorithm $\cA$ must make at least $q(t)$ queries.
\end{proof}
As a
corollary, the lower bounds of \Cref{sec:mb-lb} transfer to the one-sided-error testing regime.
 \begin{corollary}
Let $H$ be a graph and let
$t \in \mathbb{Z}^+$  and $\eps \in (0, \frac{1}{2(\chi(H)-1)})$. Every $t$-online-erasure-resilient $\eps$-tester for $H$-freeness with one-sided error must make at least $q(t)$ queries, where
\begin{itemize}
    \item $q(t) = \Omega(t)$ if $H = C_k$ for $k \geq 3$,
    \item $q(t) = \Omega(t^2)$ if $H = K_4$,
    \item $q(t) = \Omega(kt)$ if $H = K_{2,k}$ for $k \geq 2$, and
    \item $q(t) = \Omega(t^{m_2(H)-1})$ for all $H$ with at least three non-isolated vertices, where $m_2(H)$ is as in \Cref{def:m2}.
\end{itemize}
\end{corollary}
\begin{proof}
Apply \Cref{obs:mb-tester-queries} along with \Cref{thm:mb-cycle-lb,thm:mb-4clique-lb,thm:mb-K_2_k-lb,thm:mb-general-lb}.
\end{proof}

\section{Testing with two-sided error}

In this section, we consider online-erasure-resilient
$H$-freeness testing with two-sided error. We give
an $O(1/\eps)$-query
tester
for bipartite $H$
and
a lower bound of $\Omega(t)$ on the query complexity of every $\frac{1}{4 \chi(H)}$-tester
for non-bipartite $H$.

\subsection{Testing bipartite subgraph freeness with two-sided error}
In this section, we give our tester with two-sided error for testing $H$-freeness when $H$ is bipartite.
\begin{theorem}
\label{thm:2sided-bipartite}
Let $\eps \in (0, 1)$, $t \leq \frac{\eps^2}{170} \binom{n}{2}$,
and let $H$ be a fixed bipartite graph.
There exists a (two-sided error) nonadaptive $t$-online-erasure-resilient $\eps$-tester
for $H$-freeness on
graphs $G = ([n], E)$ with sufficiently many nodes with query complexity $O(\frac{1}{\eps})$.
\end{theorem}

Consider the following algorithm:
Query $q:= \ceil{\frac{16}{\eps}}$ pairs $\{u, v\} \in \binom{[n]}{2}$ sampled uniformly and independently at random.
If at least $\frac{\eps q}{2}$
query answers $\cO(\{u, v\})$
are
$1$, reject. Otherwise, accept.

\begin{lemma}
\label{lem:2sided-bipartite-free-bd}
Let $H$ be a {fixed} bipartite graph.
If
$G$ is an $H$-free graph with sufficiently many nodes, then a uniform pair is an edge of $G$
with probability at most $\frac{\eps}{10}$.
\end{lemma}
\begin{proof}
Since $G$ is $H$-free, it has at most $\ex(n, H)$ edges,
so the probability that a specific query is an edge is at most $\frac{\ex(n, H)}{\binom{n}{2}}$.
Since $H$ is bipartite, $\ex(n, H) = o(n^2)$ by the \erdosstone Theorem \cite{ErdosS46}.
This implies $\frac{\ex(n, H)}{\binom n2} \leq \frac{\eps}{10}$
for sufficiently large $n$, as desired.
\end{proof}

\begin{proof}[Proof of \Cref{thm:2sided-bipartite}]
We must show that: (a) if $G$ is $\eps$-far from $H$-free, then the above algorithm rejects with probability at least $\frac{2}{3}$, and (b) if $G$ is $H$-free, then the algorithm accepts with probability at least $\frac{2}{3}$.

If $G$ is $\eps$-far from $H$-free, then it clearly has at least $\eps \binom{n}{2}$ edges. By the bound on $t$, the total number of edges erased by the adversary is at most $qt \leq \frac{17}{\eps} \cdot \frac{\eps^2}{170} \binom{n}{2} = \frac{\eps}{10} \binom{n}{2}$,
so the number of non-erased edges in $G$ is always at least $\frac{9 \eps}{10} \binom{n}{2}$.
Let $X$ denote the number of queries $\cO(\{u, v\})$ made by the algorithm that return $1$.
Since a non-erased edge is queried with probability at least $\frac{9 \eps}{10}$ on every query, conditioned on all previous queries and erasures, $X$ is at least as large as $X' \sim \text{Bin}(q, \frac{9\eps}{10})$ in distribution, and we have $\E[X'] = q \cdot \frac{9 \eps}{10} \geq \frac{144}{10}$. Since the algorithm rejects if and only if $X \geq \frac{\eps q}{2}$, by a Chernoff bound applied to $X'$, it incorrectly accepts with probability
\begin{align*}
\Pr \left[X < \frac{\eps q}{2} \right]
&\leq \Pr \left[X' < \frac{\eps q}{2} \right]
\leq \Pr \left[X' \leq \left(1 - \frac{4}{9}\right) \E[X']\right]
\leq \exp \left(- \frac{1}{2} \left(\frac{4}{9}\right)^2 \cdot \frac{144}{10}\right)
< \frac{1}{3},
\end{align*}
so it correctly rejects with probability at least $\frac{2}{3}$.

If $G$ is $H$-free, then, by \Cref{lem:2sided-bipartite-free-bd}, we have $\E[X] \leq q \cdot \frac{\eps}{10}$. By Markov's inequality, the algorithm incorrectly rejects with probability
\[
\Pr \left[X \geq \frac{\eps q}{2} \right] \leq \frac{\eps q/10}{\eps q / 2} = \frac{1}{5} < \frac{1}{3},
\]
so it correctly accepts with probability at least $\frac{2}{3}$, completing the proof.
\end{proof}

\subsection{Testing non-bipartite subgraph freeness with two-sided error}\label{sec:2sided-lb-non-bipartite}

In this section, we prove a lower bound of $\Omega(t)$ on the query complexity of  every
$t$-online-erasure-resilient $H$-freeness $\eps$-tester with two-sided error, where $H$ is a non-bipartite graph.
The idea is to construct an online adversarial strategy so that every query that a tester can successfully obtain involves a new node.
We define two hard distributions on positive and negative instances, respectively, such that, under this adversarial strategy, every (non-erased) answer has probability exactly $\frac{1}{2}$ under both distributions, independent of previous answers.
Thus, no low-query
deterministic tester is able to distinguish these distributions.

\begin{theorem}
\label{thm:subgraph-freeness-lb}
   Let $H$ be a non-bipartite graph with chromatic number $\chi(H)$.
   Every $t$-online-erasure-resilient $\frac{1}{4\chi(H)}$-tester with two-sided error for $H$-freeness
   for graphs on sufficiently many nodes
   must make $\Omega(t)$ queries.
\end{theorem}

\begin{proof}
Define two graph distributions $\cD^+$ and $\cD^-$ on node set $V$ as follows. For both $\cD^+$ and $\cD^-$, partition $V$ into sets $L$ and $R$ by including each node $v \in V$ in $L$ with probability $\frac{1}{2}$ independently of all other nodes.
\begin{itemize}
    \item For $G \sim \cD^+$, the edge set is $\{\{u, v\} :  u \in L, v \in R\}$, creating a complete bipartite graph between $L$ and $R$.
    \item For $G \sim \cD^-$, the edge set is $\binom{L}{2} \cup \binom{R}{2}$, creating two disjoint cliques on $L$ and $R$.
\end{itemize}
Every graph $G \sim  \cD^+$ is bipartite, and thus $H$-free. We now show that every graph $G \sim \cD^-$ is far from being $H$-free.

\begin{claim}
    Let $H$ be a graph with chromatic number $\chi(H)$. Every graph $G \sim \cD^-$ on sufficiently many nodes is $\frac{1}{4 \chi(H)}$-far from being $H$-free.
\end{claim}
\begin{proof}
    By the Erdős–Stone Theorem \cite{ErdosS46}, every $n$-node $H$-free graph
    has at most $(1-\frac{1}{\chi(H)-1} + o(1))\cdot \binom{n}{2}$ edges. Namely, there exists a function $f \colon \mathbb{N} \to \mathbb{R}$ satisfying $\lim_{n \to \infty} \frac{f(n)}{\binom{n}{2}} = 0$ such that every $H$-free graph on $m \geq \frac{n}{2}$ nodes has at most $(1 - \frac{1}{\chi(H)-1}) \binom{m}{2} + f(m)$ edges.
    A graph $G \sim \cD^-$ is partitioned into two complete subgraphs on $L$ and $R$ and has $\binom{|L|}{2} + \binom{n-|L|}{2} \geq 2\binom{n/2}{2} = \frac{n}{2}(\frac{n}{2}-1)$ edges.
    Without loss of generality,
    suppose that $m = |L| \geq \frac{n}{2} \geq |R|$.
    Since $L$ is complete, the
    number of edges to remove from $L$ to make it $H$-free is $\binom m2 - \left(\left(1-\frac{1}{\chi(H)-1}\right)\binom{m}{2} + f(m)\right) = \frac{1}{\chi(H)-1} \binom{m}{2} - f(m)$.
    Thus, the distance from $G$ to being $H$-free is at least
    \[
    \frac{\frac{1}{\chi(H)-1} \binom{m}{2} - f(m)}{\binom{n}{2}} \geq \frac{\frac{1}{\chi(H)-1} \binom{n/2}{2} - f(m)}{\binom{n}{2}} \geq \frac{1}{4 \chi(H)}
    \]
    for sufficiently large $n$, completing the proof.
\end{proof}

We now prove the theorem. Fix a deterministic $q$-query algorithm $\cA$, where $q \leq \frac{t}{4}$.
We define an adversarial strategy as follows: After each query $\{u,v\}$ made by $\cA$,
the adversary erases up to $t$ pairs of the form $\{u,w\}$ and $\{v,w\}$, where $w$ appears in a previous query. The $j$-th query by the tester creates at most $4(j-1)$ new pairs of this form, and the adversary can erase all
of them since $t \geq 4q \geq 4(j-1)$. By erasing all such edges, the adversary prevents the tester from seeing any cycles in the graph.

Let $\{u_1, v_1\}, \ldots, \{u_q, v_q\}$ be the queries made by $\cA$. Assume
w.l.o.g.\
that each query includes a node not appearing in previous queries (as all other non-repeated queries are answered by $\perp$ under the adversarial strategy).

We now argue that $\dplusview$ and $\dminusview$ (\Cref{thm:yaos-principle-erasure}) are identical.
Let $\cD \in \{\cD^+, \cD^-\}$ and $G = (V, E) \sim \cD$.
Let $a_1, \ldots, a_{q} \in \{0, 1\}$. We prove that the probability that $\cA$ sees $a_1, \ldots, a_{q}$ as the sequence of answers to the queries $\{u_1, v_1\}, \ldots, \{u_{q}, v_{q}\}$ is exactly $\left(\frac{1}{2}\right)^{q}$ by showing that each answer $a_i$ appears with probability $\frac{1}{2}$ for all $i \in [q]$, and that all answers are mutually independent.

Define the random variable $X_i = \ind\left[\{u_i,v_i\}\in E\right]$ as the indicator for the presence of the edge $\{u_i, v_i\}$ in $G$.
Note that $\Pr_{G \sim \cD} \left[X_i = a_i\right] = \frac{1}{2}$ for all $i \in [q]$, since each node is placed into $L$ or $R$ with probability $\frac{1}{2}$.
Since at least one of $u_i$ or $v_i$ is not in $\{u_1,\dots, u_{i-1},v_1,\dots,v_{i-1}\}$,
random variable $X_i$ is independent of $X_1, \ldots, X_{i-1}$,
giving
\[
\Pr_{G\sim\cD}\left[\bigcap_{i=1}^q \left(X_i = a_i\right) \right]
= \prod_{i=1}^q \Pr_{G\sim\cD} \left[X_i = a_i \right] = \left(\frac{1}{2}\right)^q.
\]
Thus, each view $(a_1, \ldots, a_{q})$ has equal probability under $\cD^-$ and $\cD^+$,
so $D_{TV}(\cD^+\text{-view},\cD^-\text{-view})=0$.
By \Cref{thm:yaos-principle-erasure},
every $t$-online-erasure-resilient $\frac{1}{4\chi(H)}$-tester for $H$-freeness
must make $\Omega(t)$ queries, as desired.
\end{proof}

\section*{Acknowledgments}
SC was supported by the Undergraduate Research Opportunities Program at Boston University while this work was completed. EL was supported by the Apple AIML Scholarship. AZ was supported by the NSERC Canada Graduate Research Scholarship (CGRS-D).

\appendix

\section{Yao's Minimax Principle with Online Erasures}\label{sec:yao}

The following adaptation of Yao's principle is used
in \Cref{sec:2sided-lb-non-bipartite}. Let $D_{TV}$ denote the total variation distance between two distributions.
\begin{theorem}[Yao's Principle with Online Erasures, Corollary 9.4 of \cite{KalemajRV23}]
\label{thm:yaos-principle-erasure}
To prove a worst-case query lower bound $q$ for randomized online-erasure-resilient testers, it suffices to give
\begin{itemize}
    \item a randomized erasure strategy $\cS$,
    \item a distribution $\cD^+$ on positive instances of size $n$, and
    \item a distribution $\cD^-$ on instances of size $n$ that are negative with probability at least $\frac{6}{7}$,
\end{itemize}
   such that $D_{TV}(\cD^+\text{-}view, \cD^-\text{-}view) < \frac{1}{6}$ for every deterministic $q$-query algorithm $\cA$ that accesses the input via an online adversarial erasure oracle with strategy $\cS$, where $\cD\text{-}view$ denotes the distribution of answers received by $\cA$ on input $x \sim \cD$.
\end{theorem}

\printbibliography[heading=bibintoc]

\end{document}